\documentclass[]{aastex702}

 \usepackage{amsmath}
\usepackage{multirow}
\usepackage{makecell}

\def\cof {$^{12}\mathrm{CO}~(J=1\rightarrow0)$}

\def\vlsr{$V_{\rm LSR}$}
\def\tex{$T_{\rm ex}$}

\def\largestQ1{G034.4$+$01.0}

\def\cofs {$^{12}\mathrm{CO}$}
\def\coss {$^{13}\mathrm{CO}$}
\def\cots{$\mathrm{C}^{18}\mathrm{O}$}
\def\deg  {\ifmmode {^\circ}\else {$^\circ$}\fi}

\def\kms     {km~s$^{-1}$}
\usepackage{booktabs}
\usepackage{chngcntr}

\date{\today}
\submitjournal{ApJ}

\shorttitle{Cloud classification and statistics}
\shortauthors{Yan et al.} 

\begin{document}




\title{Three-type Classification and Characterization of Galactic Molecular Clouds}

\correspondingauthor{Qing-Zeng Yan}

\author[0000-0003-4586-7751]{Qing-Zeng Yan}
\affil{Purple Mountain Observatory, 
 Chinese Academy of Sciences, 10 Yuanhua Road, Nanjing 210033, China}
  \affil{State Key Laboratory of Radio Astronomy and Technology, Purple Mountain Observatory, Chinese Academy of Sciences, 10 Yuanhua Road, Nanjing 210033, China}
\email{qzyan@pmo.ac.cn}

\author[0000-0001-7768-7320]{Ji Yang}
\affil{Purple Mountain Observatory, 
 Chinese Academy of Sciences, 10 Yuanhua Road, Nanjing 210033, China}
  \affil{State Key Laboratory of Radio Astronomy and Technology, Purple Mountain Observatory, Chinese Academy of Sciences, 10 Yuanhua Road,  Nanjing 210033, China}
\email{jiyang@pmo.ac.cn}

\author[0000-0001-8923-7757]{Chen Wang}
\affil{Purple Mountain Observatory, 
 Chinese Academy of Sciences, 10 Yuanhua Road, Nanjing 210033, China}
 \email{wangchen@pmo.ac.cn}
 
 \author[0000-0002-0197-470X]{Yang Su}
\affil{Purple Mountain Observatory, 
 Chinese Academy of Sciences, 10 Yuanhua Road, Nanjing 210033, China}
  \affil{State Key Laboratory of Radio Astronomy and Technology, Purple Mountain Observatory, Chinese Academy of Sciences, 10 Yuanhua Road,  Nanjing 210033, China}
 \email{yangsu@pmo.ac.cn}
 
   \author[0000-0003-2549-7247]{Shaobo Zhang}
\affil{Purple Mountain Observatory, 
 Chinese Academy of Sciences, 10 Yuanhua Road, Nanjing 210033, China}
  \affil{State Key Laboratory of Radio Astronomy and Technology, Purple Mountain Observatory, Chinese Academy of Sciences, 10 Yuanhua Road,  Nanjing 210033, China}
 \email{shbzhang@pmo.ac.cn}

   \author[0000-0003-2418-3350]{Xin Zhou}
\affil{Purple Mountain Observatory, 
 Chinese Academy of Sciences, 10 Yuanhua Road, Nanjing 210033, China}
  \affil{State Key Laboratory of Radio Astronomy and Technology, Purple Mountain Observatory, Chinese Academy of Sciences, 10 Yuanhua Road,  Nanjing 210033, China}
 \email{xinzhou@pmo.ac.cn}

   \author[0000-0002-3904-1622]{Yan Sun}
\affil{Purple Mountain Observatory,
 Chinese Academy of Sciences, 10 Yuanhua Road, Nanjing 210033, China}
 \affil{State Key Laboratory of Radio Astronomy and Technology, Purple Mountain Observatory, Chinese Academy of Sciences, 10 Yuanhua Road,  Nanjing 210033, China}
 \email{yansun@pmo.ac.cn}




 
\begin{abstract}  

In this work, we perform a classification and statistical analysis of molecular clouds based on a catalog of 103,517 clouds from the Milky Way Imaging Scroll Painting (MWISP) survey. On the basis of detections of three CO isotopologue emission lines, we propose a three-type cloud classification: Type 1 (only \cofs\ detected; 89.6\%), Type 2 (both \cofs\ and \coss\ detected; 10.1\%), and Type 3 (\cofs, \coss, and \cots\ all detected; 0.3\%). Under the new classification, the three cloud types exhibit systematic trends in their physical properties. Angular area, excitation temperature ($T_{\mathrm{ex}}$), velocity dispersion, and flux all show a monotonic increase  from Type~1 to Type~3 clouds. In contrast, $\tau(^{13}\mathrm{CO})$ is comparable between Type~2 and Type~3 clouds, exhibiting weaker correlations with other cloud properties. The predominance of Type 1 clouds and their small sizes place important constraints on theories of cloud formation and evolution. Using cloud area and volume density as proxies for evolutionary trends, we find evidence for the progressive decoupling of clumps (or cores) from  their  lower-density environments,  as reflected  in the distributions of equivalent line width, centroid separation, and line-profile similarity.  The typical relative uncertainties in  $T_{\mathrm{ex}}$, $\tau(^{13}\mathrm{CO})$, $N(^{13}\mathrm{CO})$, $\tau(\mathrm{C}^{18}\mathrm{O})$, and $N(\mathrm{C}^{18}\mathrm{O})$ are approximately 11\%, 38\%, 25\%, 33\%, and 25\%, respectively. Including uncertainties in distance  and CO abundance, molecular cloud masses derived from CO emission are uncertain at the $\sim26\%$ level, potentially limiting the accuracy of virial analyses. This three-type classification, together with the corresponding statistics, provides an accurate characterization of Galactic molecular clouds and serves as a foundation for future studies of molecular cloud formation, cloud evolution, and star formation. 
\end{abstract}


 

\section{Introduction} \label{sec:intro}


Classification is a fundamental strategy for understanding astronomical systems, such as stars \citep[e.g.,][]{1944ApJ...100..137B,2017MNRAS.464.2610F} and galaxies \citep[e.g.,][]{2001AJ....122.1861S,2008MNRAS.389.1179L}. This approach has also been widely applied to molecular clouds, which have been classified from various perspectives, including morphology (e.g., filamentary and non-filamentary clouds; \citealt{2021ApJS..257...51Y,2022A&A...663A..56N}), mass scale (e.g., giant molecular clouds (GMCs); \citealt{1987ApJ...319..730S,2023ASPC..534....1C}), radial velocity (e.g., high-velocity clouds; \citealt{1999Natur.402..386R}),  galactic environments (e.g., clouds in spiral arms, interarm regions, bars, and galaxy centers;  \citealt{2021MNRAS.502.1218R,2024ApJ...964...13F,2024ApJ...971L...6S}), and star formation  (e.g., star-forming vs. quiescent clouds; \citealt{2009A&A...508L..35K,2024PASJ...76.1059D}). However, these classification schemes often focus on molecular clouds with particular or extreme properties, while a systematic classification applicable to the broader population of molecular clouds remains relatively limited. Effective classification can reveal intrinsic differences among molecular cloud populations and, when combined with statistical analysis, provide a powerful approach for characterizing and studying molecular clouds.
 
However, robust classification and statistics   require high-quality samples, which in turn depend on large-scale surveys. Molecular hydrogen (H$_2$), the primary constituent of molecular clouds, lacks a permanent electric dipole moment because it is a symmetric homonuclear molecule, making it difficult to observe directly in the cold molecular gas that dominates molecular clouds. Instead, CO and its isotopologues are widely used as tracers of molecular hydrogen and play a critical role in studies of molecular clouds \citep[see][for a review]{2015ARA&A..53..583H}.

 Early studies of molecular clouds were limited by observational capabilities, and cloud samples were often compiled from the literature, resulting in a bias toward GMCs. Cloud identification in these studies frequently relied on visual inspection or brightness-temperature contours \citep[e.g.,][]{1980ApJ...239L..53C,1985ApJ...292L..19S}. Nevertheless, these early studies were still able to establish fundamental scaling relations of molecular clouds \citep[e.g.,][]{1981MNRAS.194..809L,1987ApJ...319..730S}, suggesting that such relations are relatively robust against sample selection effects.

 Subsequently, the sensitivity and sky coverage of CO surveys improved substantially \citep[e.g.,][]{1998ApJS..115..241H,2001ApJ...547..792D}.  This improvement in data quality motivated the development of automated structure-identification algorithms, enabling the construction of more complete and less biased cloud catalogs. Methods such as Clumpfind \citep{1994ApJ...428..693W} and dendrogram-based techniques \citep{2008ApJ...679.1338R} have been widely adopted to systematically extract cloud structures from large datasets \citep[e.g.,][]{2003ApJS..144...47B,2016ApJ...822...52R,2017ApJ...834...57M}. With these advances, statistical studies have revealed the large-scale Galactic distribution of molecular clouds \citep[e.g.,][]{2001ApJ...547..792D,2006ApJS..163..145J} and highlighted environmental dependencies in cloud scaling relations \citep{2009ApJ...699.1092H}.

More recently, tracers of molecular clouds and the corresponding catalogs have become increasingly diverse, extending to CO isotopologue lines \citep[e.g.,][]{2009ApJS..182..131R,2021A&A...654A.144B} as well as high-$J$ CO transitions \citep[e.g.,][]{2019MNRAS.483.4291C,2019A&A...632A..58R,2021MNRAS.500.3027D}.  The resulting increase in data volume and structural complexity has motivated the development of more sophisticated clustering algorithms for identifying molecular clouds and their substructures in position–position–velocity (PPV) data cubes. Recent approaches include graph-based segmentation, density-based clustering, and structure identification methods, such as Spectral Clustering for Interstellar Molecular Emission Segmentation \citep[SCIMES;][]{2015MNRAS.454.2067C}, Density-Based Spatial Clustering of Applications with Noise \citep[DBSCAN;][]{2022AJ....164...55Y}, and Directional and Positional Consistency between Clumps and Filaments \citep[DPConCFil;][]{2025ApJS..276...27J}.

Although cloud catalogs depend on survey sensitivity, spatial resolution, and algorithmic choices \citep{2022AJ....164...55Y,2023MNRAS.523.1832R}, they facilitate robust statistical investigations of molecular cloud populations. As a result, cloud catalogs have been widely used to investigate global properties of clouds \citep[e.g.,][]{2009ApJ...699.1092H,2024ApJ...968L..14Y,2025MNRAS.539.3617Y} and to extend similar statistical analyses to external galaxies \citep[e.g.,][]{2021MNRAS.502.1218R,2021MNRAS.504.6198M}.

A major step forward came with the first data release (DR1) of the Milky Way Imaging Scroll Painting (MWISP) survey \citep{2026ApJS..282...65Y}, from which a catalog of 103,517 molecular clouds was constructed based on uniform observations of multiple CO isotopologues. This dataset features wide sky coverage, high sensitivity, and moderate spatial resolution, providing a homogeneous framework for statistical studies of molecular clouds.  Studies based on MWISP data have already demonstrated the survey's capability in probing Galactic structure and the statistical properties of GMCs \citep[e.g.,][]{2015ApJ...798L..27S,2021ApJ...910..131S,2024ApJ...971L...6S,2024ApJ...977L..35S,2022AJ....164...55Y}.

In this paper, we present a systematic analysis of 103,517 molecular clouds in the MWISP DR1 catalog, focusing on their classification and statistical properties. This large and homogeneous sample provides a comprehensive view of the physical properties of Galactic molecular clouds. The paper is organized as follows. Section~\ref{sec:codata} describes the CO spectral data and cloud classification. Section~\ref{sec:cloudstat} presents the statistical properties of the cloud population. Section~\ref{sec:dense} focuses on clump and core properties. Section~\ref{sec:discussion} discusses the implications of our results, and Section~\ref{sec:conclusion} summarizes the main conclusions.


\begin{deluxetable*}{c|c|c|c}
 
\tablewidth{0pt}
\tablecaption{Classification of molecular clouds and their median properties \label{tab:classification}}
\tablehead{
  Cloud classification   & \colhead{Type 1} & \colhead{Type 2} & \colhead{Type 3}
}
\startdata  
     \hline 
    Lines detected   & \cofs & \cofs,\coss  & \cofs,\coss,\cots  \\
     \hline 
  Number of clouds  & 92,727  & 10,486   & 304  \\
      Fraction  &  89.6\%  &  10.1\%   &  0.3\%  \\
   \hline 
 \raisebox{0.9cm}{Schematic\tablenotemark{a}}      & \includegraphics[width=1.85cm, height=1.85cm]{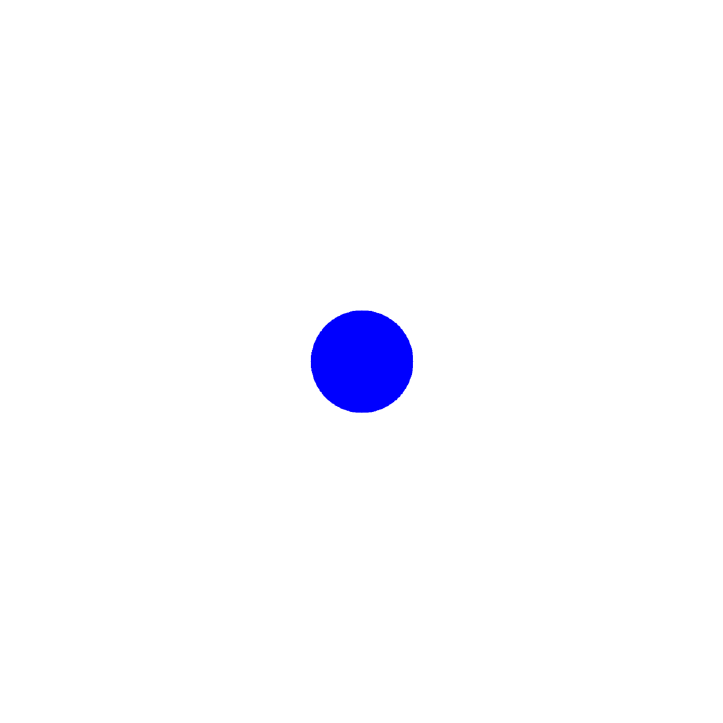}   &  \includegraphics[width=1.85cm, height=1.85cm]{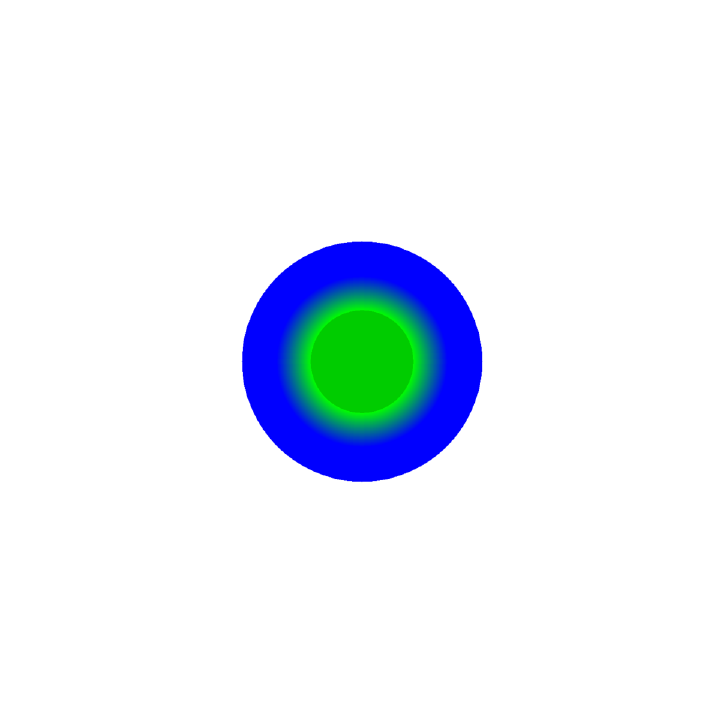}  &  \raisebox{-0.05cm}{ \includegraphics[width=1.85cm, height=1.85cm]{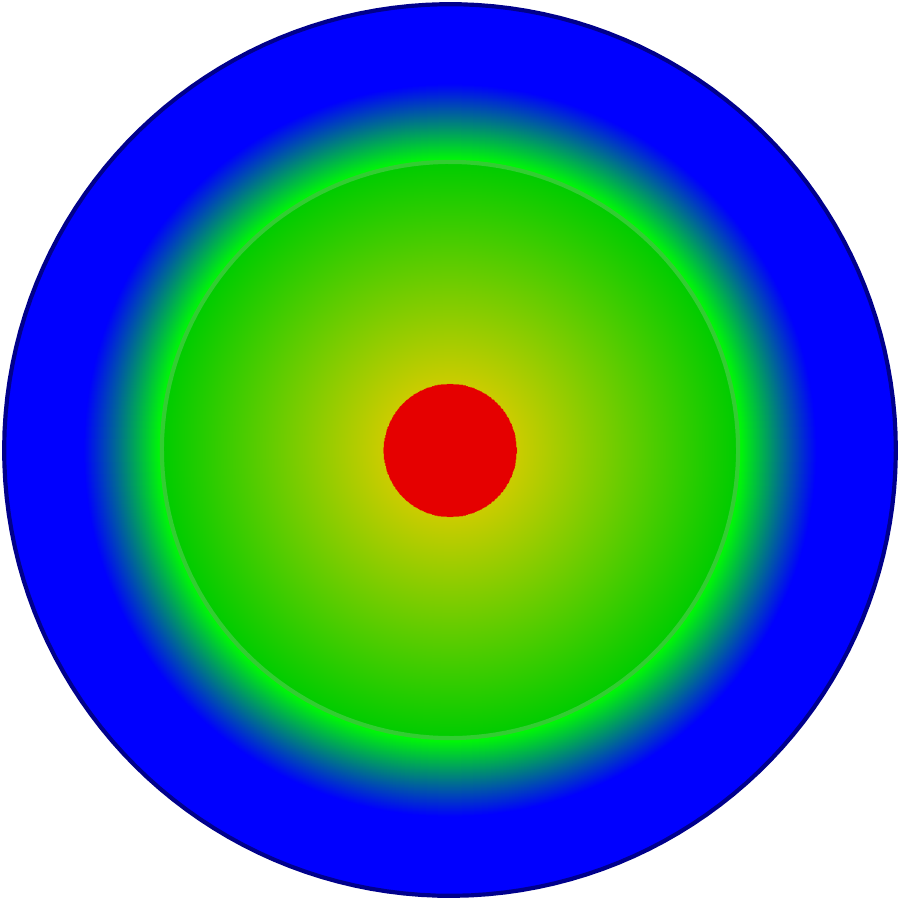}  } \\
\hline
 \makecell{$^{12}$CO angular area\tablenotemark{b}\rule{0pt}{2.5ex}\\(arcmin$^2$)}     &   7.00$^{+11.25}_{-3.75}$  &   38.25$^{+125.00}_{-26.75}$  &  313.12$^{+2614.83}_{-263.37}$    \\
\hline
 \makecell{$^{12}$CO brightness temperature\tablenotemark{c}\rule{0pt}{2.5ex}\\(K)}     &    1.48$^{+0.21}_{-0.17}$  &  2.05$^{+0.47}_{-0.30}$  &   2.99$^{+1.00}_{-0.64}$  \\
\hline
 \makecell{$^{12}$CO velocity dispersion\rule{0pt}{2.5ex}\\(km s $^{-1}$)}     &    0.40$^{+0.29}_{-0.15}$  &  0.77$^{+0.56}_{-0.29}$  &   1.28$^{+1.08}_{-0.52}$  \\
\hline
 \makecell{$^{12}$CO flux\rule{0pt}{2.5ex}\\(K km s $^{-1}$ arcmin$^2$)}     &    6.80$^{+17.86}_{-4.42}$  &  107.00$^{+421.98}_{-79.92}$  &   2039.52$^{+16351.17}_{-1742.15}$  \\
\hline
 \makecell{$^{13}$CO angular area\rule{0pt}{2.5ex}\\(arcmin$^2$)}     & --  &   7.00$^{+21.25}_{-4.00}$   &   131.12$^{+869.03}_{-107.77}$    \\
\hline
 \makecell{$^{13}$CO brightness temperature\rule{0pt}{2.5ex}\\(K)}     & --  &   0.84$^{+0.18}_{-0.12}$   &   1.34$^{+0.38}_{-0.28}$    \\
\hline
 \makecell{$^{13}$CO velocity dispersion\rule{0pt}{2.5ex}\\(km s $^{-1}$)}     & --  &   0.39$^{+0.38}_{-0.16}$   &   0.94$^{+1.02}_{-0.40}$    \\
\hline
 \makecell{$^{13}$CO flux\rule{0pt}{2.5ex}\\(K km s $^{-1}$ arcmin$^2$)}     & --  &   4.29$^{+17.99}_{-2.98}$   &   241.70$^{+1330.70}_{-195.46}$    \\
\hline
 \makecell{C$^{18}$O angular area\rule{0pt}{2.5ex}\\(arcmin$^2$)}     & --  &  --  &   7.00$^{+21.25}_{-4.25}$    \\
\hline
 \makecell{C$^{18}$O brightness temperature\rule{0pt}{2.5ex}\\(K)}     & --  &  --  &   0.76$^{+0.11}_{-0.08}$    \\
\hline
 \makecell{C$^{18}$O velocity dispersion\rule{0pt}{2.5ex}\\(km s $^{-1}$)}     & --  &  --  &   0.37$^{+0.49}_{-0.16}$    \\
\hline
 \makecell{C$^{18}$O flux\rule{0pt}{2.5ex}\\(K km s $^{-1}$ arcmin$^2$)}     & --  &  --  &   3.27$^{+11.72}_{-2.16}$    \\
\hline
\enddata 
\tablenotetext{a}{In the schematic diagram of cloud types, the blue region corresponds to areas  where only \cofs\ is detected, the green region indicates areas where both \cofs\ and \coss\ are detected, and the red region represents areas where all three CO lines are detected.  For each cloud type, the area of the colored region is drawn in proportion to the median emission area of the representative CO isotopologue, calculated over the cloud sample of that type.}
\tablenotetext{b}{Distributions of observed cloud properties are represented by median values and $1\sigma$ intervals for each cloud type. The $1\sigma$ intervals are defined by the 16th and 84th percentiles.} 
\tablenotetext{c}{Brightness temperature values refer to the mean over each cloud; listed values are the median of these per-cloud means. } 
\end{deluxetable*}

\begin{deluxetable*}{c|c|c|c}
 
\tablewidth{0pt}
\tablecaption{The minimum and maximum values of cloud properties \label{tab:range}}
\tablehead{
  Cloud classification   & \colhead{Type 1} & \colhead{Type 2} & \colhead{Type 3}
}
\startdata   
     \hline 
 \makecell{$^{12}$CO angular area\rule{0pt}{2.5ex}\\(arcmin$^2$)}     & [1.00, 1522.00]  &   [2.00, 55861.25]  &   [7.25, 40544.50]   \\
\hline
 \makecell{$^{12}$CO brightness temperature\rule{0pt}{2.5ex}\\(K)}     &     [0.52, 3.10]   &    [0.84, 5.96]   &    [1.78, 7.68] \\
\hline
 \makecell{$^{12}$CO velocity dispersion\rule{0pt}{2.5ex}\\(km s $^{-1}$)}     &    [0.07, 6.76]  &   [0.14, 12.33]   &    [0.32, 20.52]  \\
\hline
 \makecell{$^{12}$CO flux\rule{0pt}{2.5ex}\\(K km s $^{-1}$ arcmin$^2$)}     &  [0.44, 2147.91]  &   [1.91, 289704.93]  &   [23.38, 460395.72]\\
\hline
 \makecell{$^{13}$CO angular area\rule{0pt}{2.5ex}\\(arcmin$^2$)}     & --  &   [1.00, 12207.00]  &  [3.50, 20303.00]     \\
\hline
 \makecell{$^{13}$CO brightness temperature\rule{0pt}{2.5ex}\\(K)}     & --  &   [0.28, 2.14]  &   [0.76, 2.88]   \\
\hline
 \makecell{$^{13}$CO velocity dispersion\rule{0pt}{2.5ex}\\(km s $^{-1}$)}     & --  &   [0.09, 11.73]  &    [0.20, 20.82]    \\
\hline
 \makecell{$^{13}$CO flux\rule{0pt}{2.5ex}\\(K km s $^{-1}$ arcmin$^2$)}     & --  & [0.23, 11724.85]   &   [5.77, 56631.55]  \\
\hline
 \makecell{C$^{18}$O angular area\rule{0pt}{2.5ex}\\(arcmin$^2$)}     & --  &  --  &   [1.50, 1354.25]    \\
\hline
 \makecell{C$^{18}$O brightness temperature\rule{0pt}{2.5ex}\\(K)}     & --  &  --  &  [0.40, 1.16]   \\
\hline
 \makecell{C$^{18}$O velocity dispersion\rule{0pt}{2.5ex}\\(km s $^{-1}$)}     & --  &  --  &   [0.12, 16.80]    \\
\hline
 \makecell{C$^{18}$O flux\rule{0pt}{2.5ex}\\(K km s $^{-1}$ arcmin$^2$)}     & --  &  --  &    [0.41, 920.85]  \\
\hline
\enddata 
 
\end{deluxetable*}

\section{CO Data and Cloud Samples}
\label{sec:codata}

This study is based on the DR1 of the MWISP CO survey \citep{2026ApJS..282...65Y}. The MWISP DR1 covers 2310 square degrees of the northern Galactic plane, spanning $9.75^\circ \leqslant l \leqslant 229.75^\circ$ and $|b| \leqslant 5.25^\circ$. The \cofs, \coss, and \cots\ lines were observed simultaneously. The data have an angular resolution of $\sim$50\arcsec\ and a velocity resolution of $\sim$0.16~\kms. The rms noise levels of the \cofs, \coss, and \cots\ spectra are  0.47$\pm$0.05 K, 0.25$\pm$0.03 K, and 0.25$\pm$0.03 K, respectively.

MWISP DR1 also provides a catalog of 103,517 molecular clouds identified from the CO data cubes. In this catalog, cloud edges are defined using \cofs\ emission, which traces the most extended cloud regions, while \coss\ and \cots\ emissions are treated as internal clumps and cores, respectively. A detailed description of the catalog and the identification algorithm is provided by \citet{2026ApJS..282...65Y}.  Briefly, CO emission regions are identified as independent, complete connected structures in PPV data cubes, with boundaries defined by a $2\sigma$ threshold. To exclude noise structures, we impose four criteria \citep{2020ApJ...898...80Y}: (1) a minimum projected size of $2\times2$ pixels, corresponding to approximately one beam; (2) an extent of at least three velocity channels; (3) a minimum of 16 voxels; and (4) a peak intensity of at least $5\sigma$.

In this work, we present a set of atlases for each cloud, including a composite image of the integrated intensity, stacked CO isotopologue line profiles across the cloud pixels, and maps of the excitation temperature, optical depth, and column density. These materials, available online at ScienceDB (doi: 10.57760/sciencedb.28684; private link: https://www.scidb.cn/en/anonymous/TkpubXUy), provide readers with first-hand information on each cloud.

Based on the detection of the three CO isotopologue lines, we classify molecular clouds into three distinct types. Type 1 clouds (92,727 samples) are detected only in \cofs\ emission, Type 2 clouds (10,486 samples) are detected in both \cofs\ and \coss\ emission, and Type 3   clouds (304 samples) are detected in all three CO isotopologue lines. These three types account for 89.6\%, 10.1\%, and 0.3\% of the full cloud sample, respectively. 

 This classification is based on observations, and our primary aim is to investigate whether different types of molecular clouds exhibit systematic trends. The classification may be affected by the detection limits of the observations. For example, stacking techniques \citep{2026ApJ..1008...83W} could reveal emission that is too weak to be detected in individual spectra, potentially changing the classification of clouds close to the detection limits of \coss\ and \cots\  and, consequently, their relative fractions. However, such changes are unlikely to alter the overall picture represented by the three types, given the large differences in their sample sizes. How the relative fractions would change with increased sensitivity in all three isotopologue lines remains to be determined through deeper observations.  
 
The basic properties of the three cloud types are summarized in Table~\ref{tab:classification}, which also includes a schematic diagram for each type.  In these diagrams, the blue, green, and red colors  represent \cofs, \coss, and \cots\ emission, respectively. The sizes of the colored regions are scaled according to the median angular areas of the corresponding CO isotopologue emission for each cloud type.

 The median angular areas of the cloud types are listed in Table~\ref{tab:classification}. The characteristic sizes increase systematically from Type~1 to Type~3 clouds. A notable feature is that the median angular areas of \cofs\ emission in Type~1 clouds, \coss\ emission in Type~2 clouds, and \cots\ emission in Type~3 clouds are all close to 7 arcmin$^2$. The full  ranges of cloud properties are shown in Table \ref{tab:range}.

\begin{figure*} 
 
\gridline{\fig{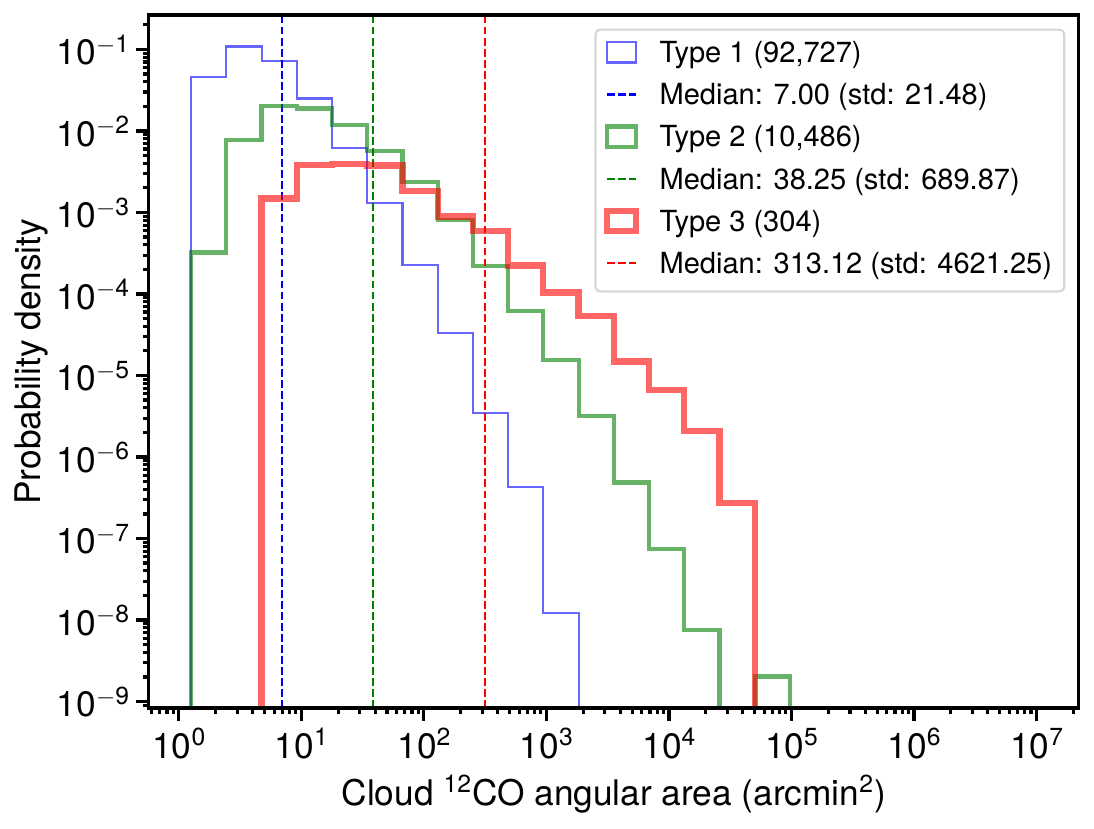}{0.47\textwidth}{}\fig{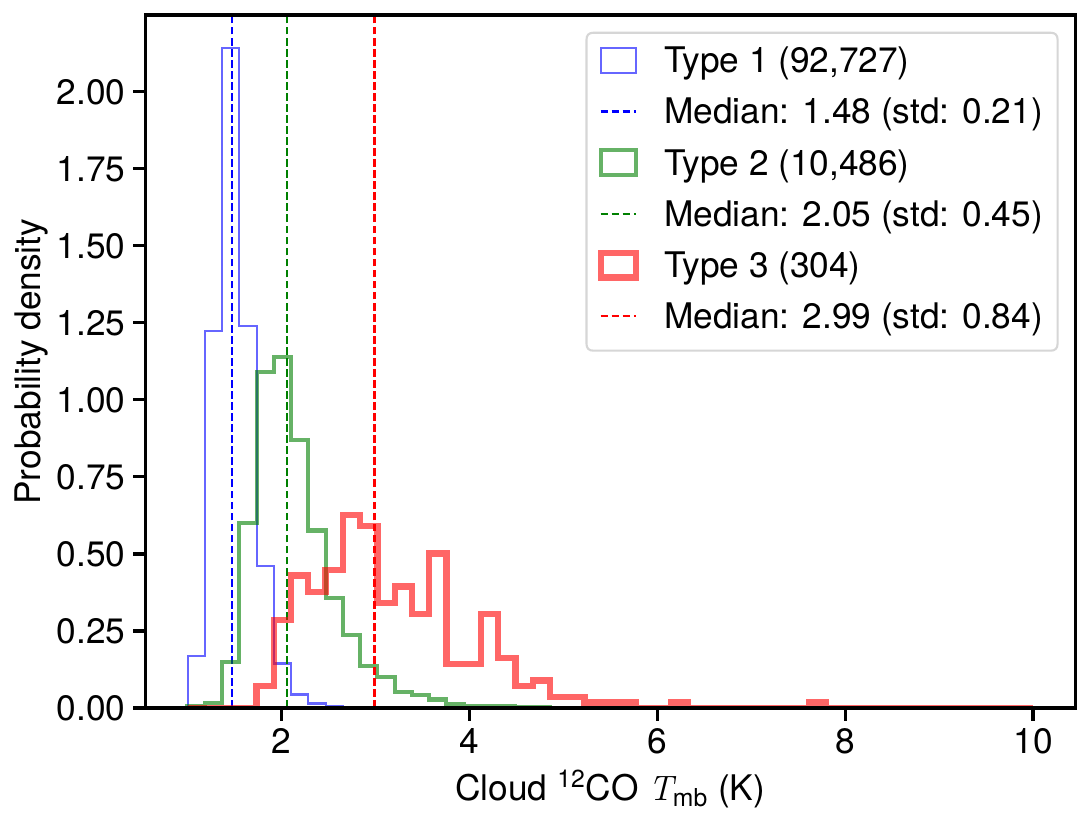}{0.47\textwidth}{} }
 
 \gridline{ \fig{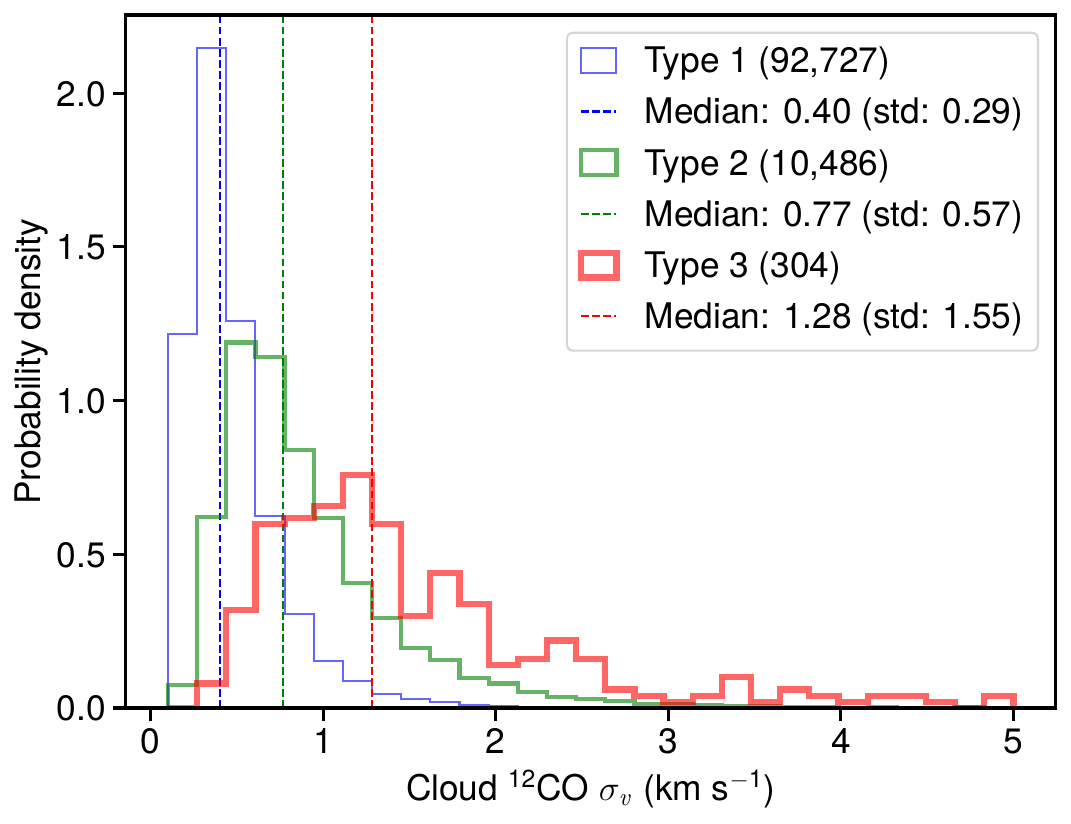}{0.47\textwidth}{} \fig{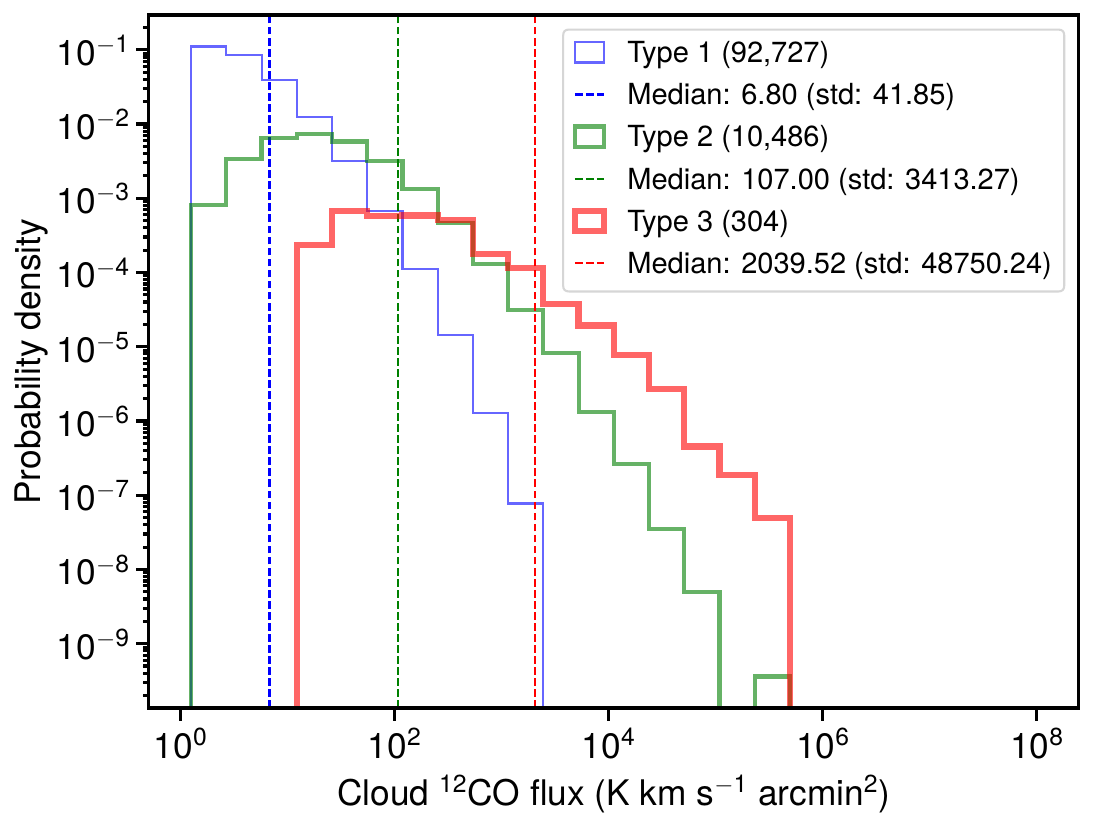}{0.47\textwidth}{} }

\caption{Distributions of four basic observational properties of three cloud types. See Table~\ref{tab:classification} for the classification of molecular clouds. $^{12}$CO $T_{\rm mb}$ is averaged over the PPV volume of each individual cloud. \label{fig:cloudStat} }
\end{figure*}

\section{Cloud properties}
\label{sec:cloudstat}

In this section, we present the measured properties and derived parameters of the three cloud types. For Type~1 clouds, the absence of \coss\ and \cots\ emission prevents estimates of optical depth and column density. Unless otherwise stated, the statistical analysis is based on cloud-averaged quantities. An alternative pixel-based analysis is discussed for comparison in Section~\ref{sec:pixelstat}.

\subsection{Distributions of Observational Properties}

Before deriving the physical parameters, we first examine the distributions of four basic observational properties: brightness temperature, angular area, velocity dispersion, and flux. As shown in Figure~\ref{fig:cloudStat}, the median values of all four properties increase systematically from Type~1 to Type~3 clouds.

\begin{figure*}
\centering
\includegraphics[scale=0.46]{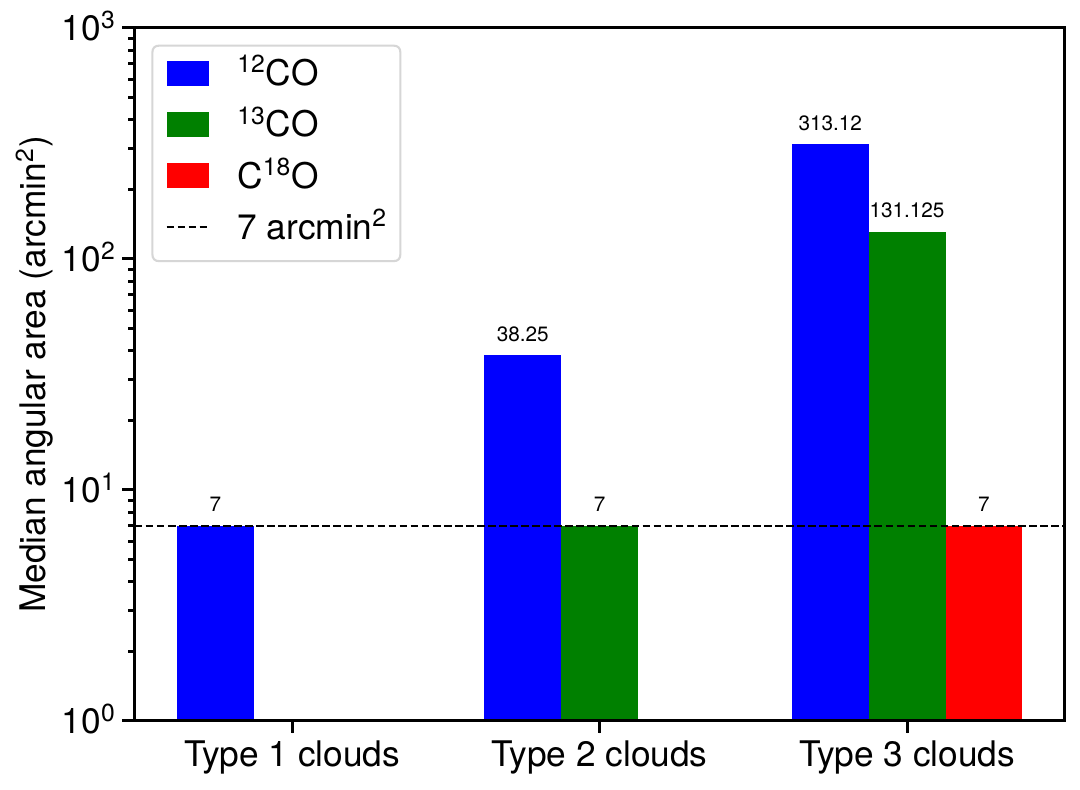} 
\caption{Comparison of the median angular areas traced by CO isotopologue emission for each cloud type. Type 1 clouds contain only \cofs\ (blue), Type 2 clouds contain both \cofs\ and \coss\ (green), and Type 3 clouds contain all three CO isotopologue lines. The median angular areas of \cofs\ in Type 1 clouds, \coss\ in Type 2 clouds, and \cots\ (red) in Type 3 clouds are all approximately 7 arcmin$^2$.  \label{fig:bararea}}
\end{figure*}

 The increase in angular area is illustrated more clearly in Figure~\ref{fig:bararea}, which shows the median emission areas of individual CO isotopologues for each cloud type. The observed area ratios among these median areas are consistent with the hierarchical structure illustrated schematically in Table~\ref{tab:classification}.

 n the absence of reliable distances for the entire sample, we use angular areas in our statistical analysis. Based on the distributions of clouds in the \vlsr\ and $l$--$b$ planes \citep[e.g.,][]{2025ApJ...989...25Y}, most Type 3 clouds appear to be local rather than distant. This interpretation is further supported by the kinematic distances estimated following \citet{2019ApJ...885..131R}, without assuming a spiral-arm association. The resulting physical-area distributions exhibit trends similar to those of the angular area distributions. 

 \begin{figure*} 

 \gridline{\fig{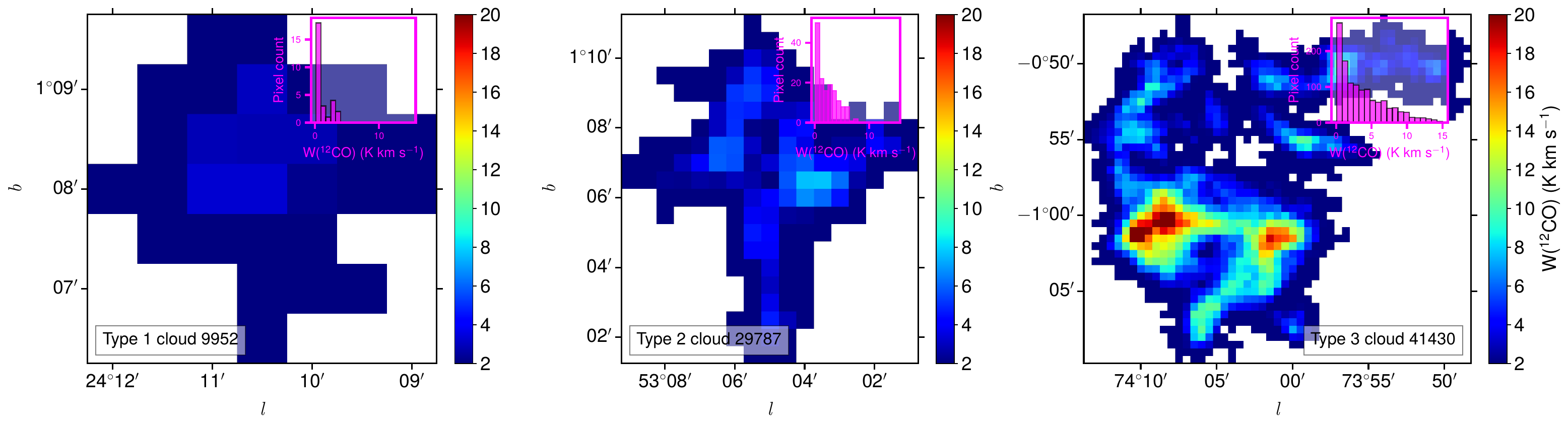}{0.95\textwidth}{} }
\gridline{\fig{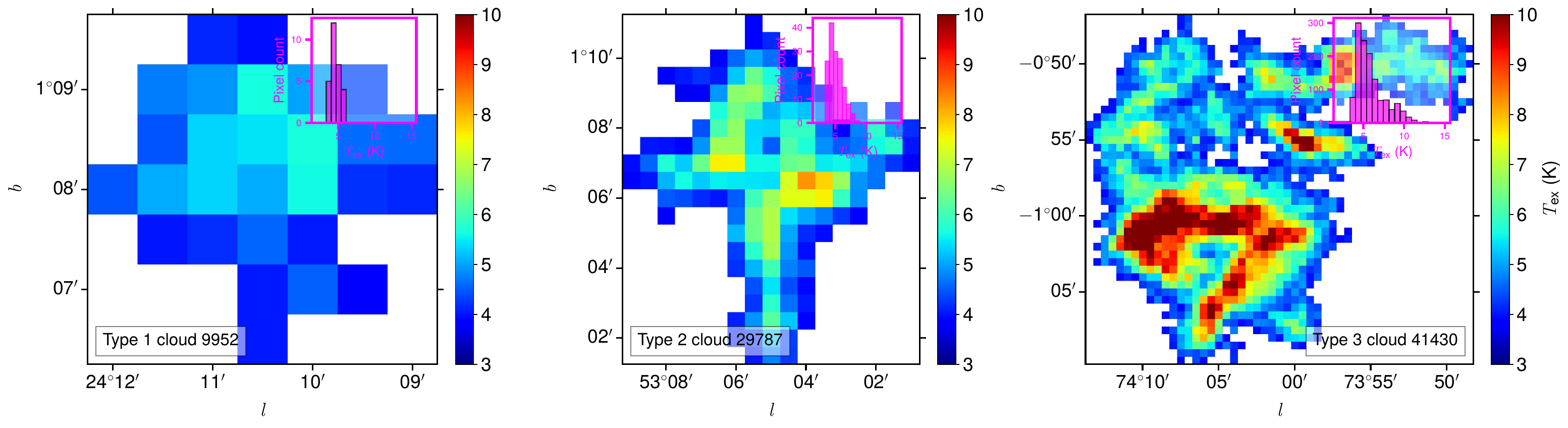}{0.95\textwidth}{}}
\caption{Integrated \cofs\ intensity maps (top row) and corresponding $T_{\rm ex}$ maps (bottom row) for three example clouds of different types. In the upper-right corner of each panel, a histogram shows the distribution of pixel values in that map. \label{fig:teximage} }

\end{figure*}

\begin{figure*} 
 
\gridline{\fig{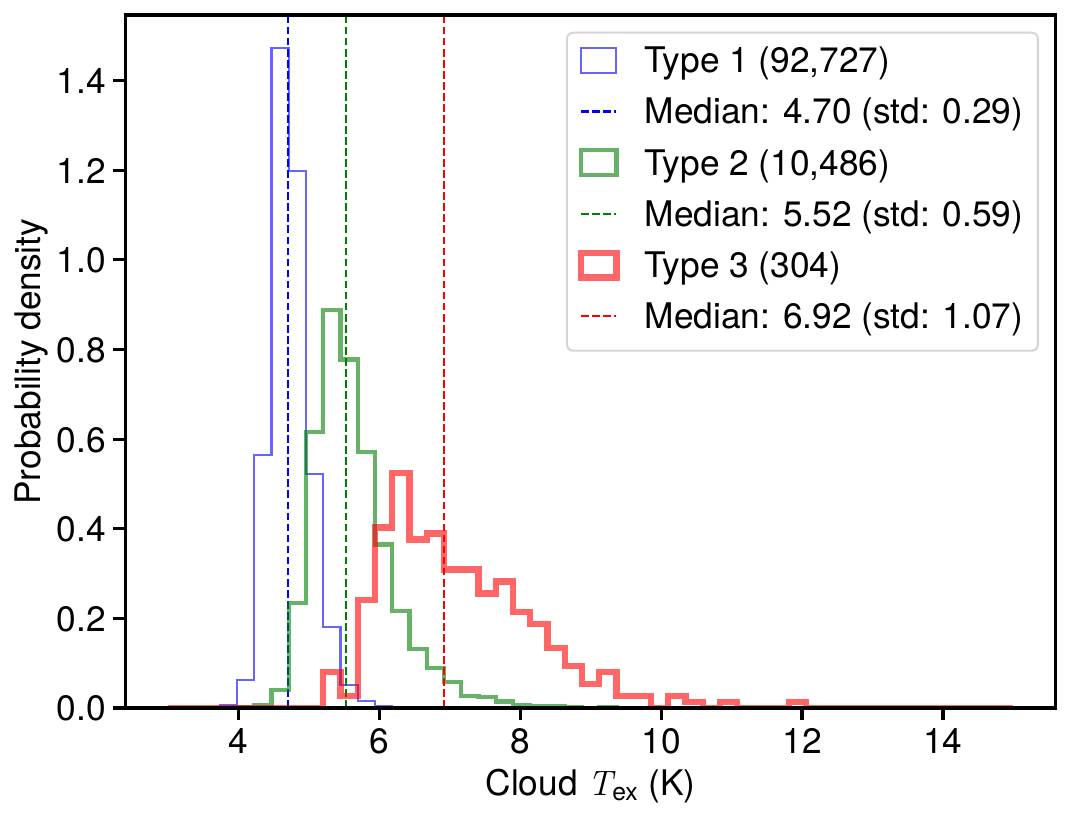}{0.33\textwidth}{} \fig{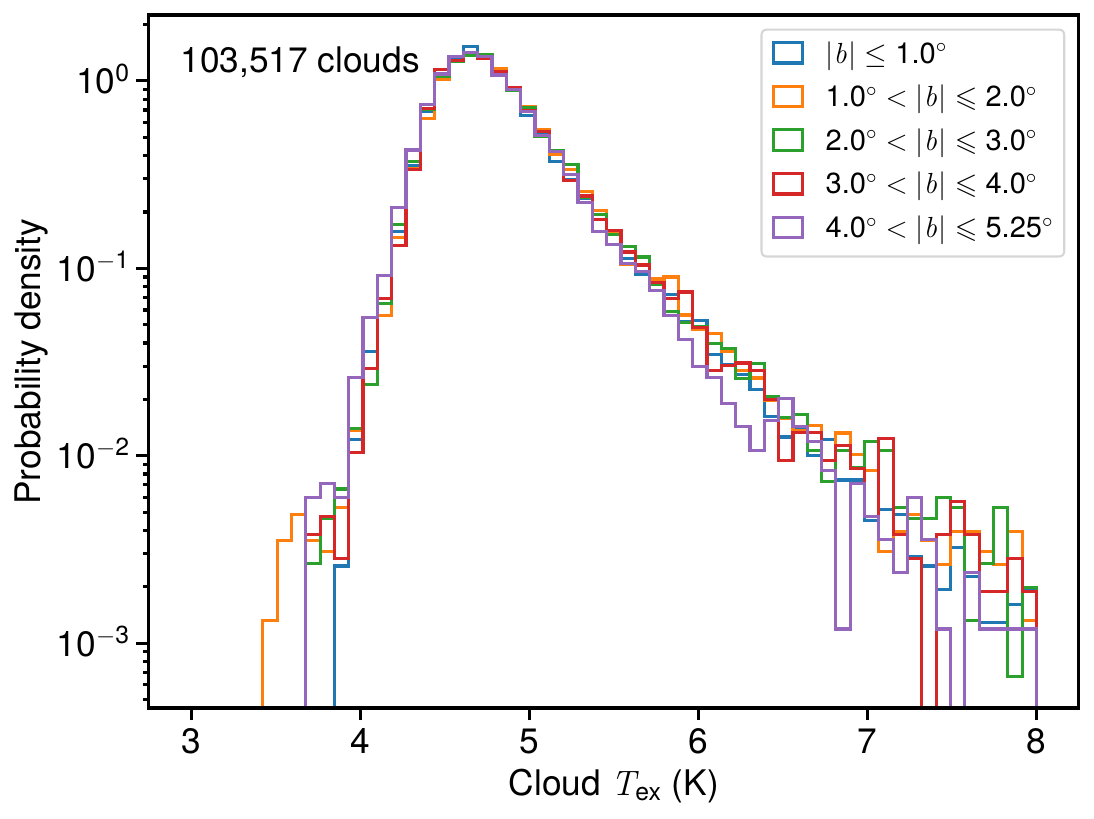}{0.33\textwidth}{}\fig{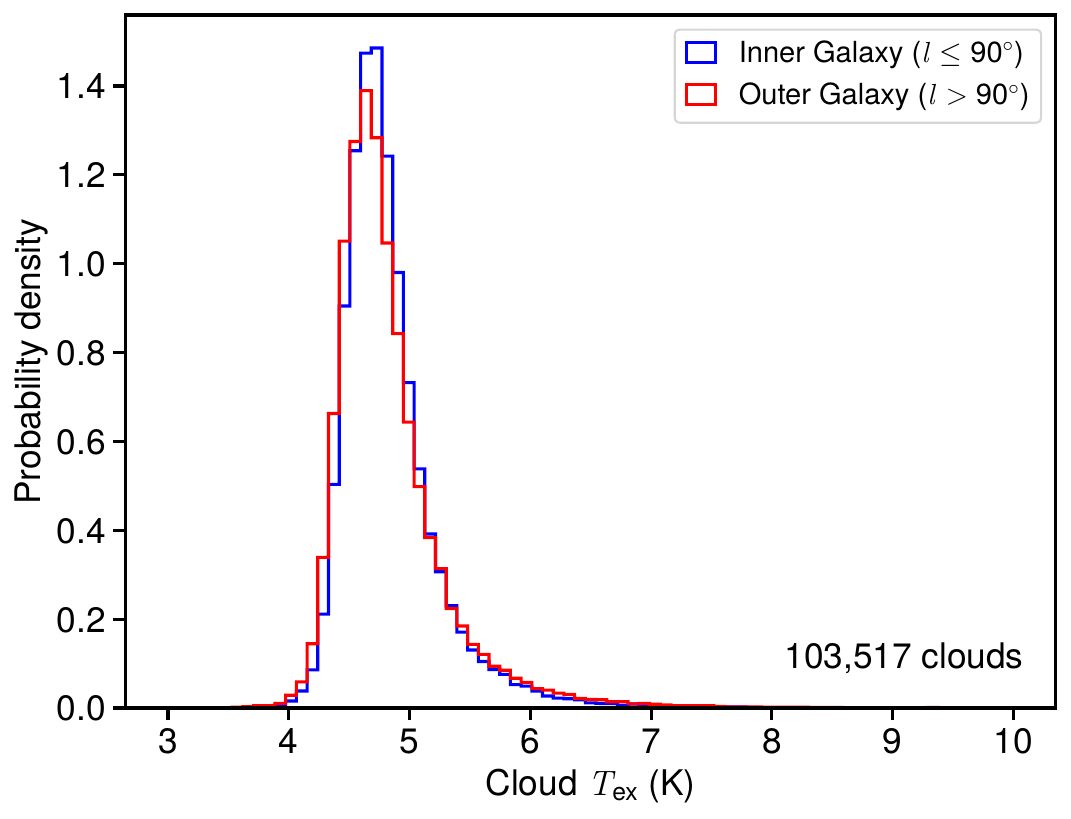}{0.33\textwidth}{} } 
 
\caption{ Distributions of cloud \tex\ for subsamples grouped by cloud type (left), Galactic latitude (middle), and Galactic longitude (right). \tex\ increases systematically from Type 1 to Type 3 clouds, but shows no significant variation with Galactic latitude or longitude.  \label{fig:texstat} }
\end{figure*}

\subsection{Excitation Temperature}

The excitation temperature can be approximately derived from optically thick emission lines, such as \cof. Previously, the excitation temperature  has been investigated using \cofs\ observations in various regions \citep[e.g.,][]{2010ApJ...723..492R,2024ApJS..275...35S}. In this work, we reexamine the excitation temperature of molecular clouds using the fully sampled MWISP DR1 data and a large cloud sample.

We derive cloud parameters following the procedure described by \citet{2008ApJ...679..481P}. Neglecting beam filling effects,  \tex\ is given by  
\begin{equation}\label{equ:tex}
T_{\rm ex} = \frac{5.5\ \rm K}{\ln{\{1+ 5.5\ \rm K /[ T_{\rm max}(^{12}\rm CO) + 0.82 ]}\}},
\end{equation} 
where  $T_{\rm max}(^{12}\rm CO)$ is the peak brightness temperature of the \cofs\ line. Both $T_{\rm ex}$ and $T_{\rm max}(^{12}\rm CO)$ are expressed in units of Kelvin.

Figure~\ref{fig:teximage} presents the \tex\ maps of three representative clouds, whose angular areas are close to the median values of their respective types. The  distributions of \tex\ for each cloud type are shown in Figure~\ref{fig:texstat}. From Type~1 to Type~3, the excitation temperature increases significantly, accompanied by a broadening of its distribution. Figure~\ref{fig:texstat} also compares samples from different $l$–$b$ regions and shows no obvious systematic differences in \tex\ among Galactic regions.

 The observed behavior of the excitation temperature may be related to cloud formation and evolutionary processes. In a simple cloud-merging scenario, the coalescence of small clouds can increase the spatial scale of a molecular cloud but does not necessarily lead to higher excitation temperatures. Therefore, the observed increase in excitation temperature suggests that additional physical processes are required to explain this trend.

 \begin{figure*} 

 \gridline{\fig{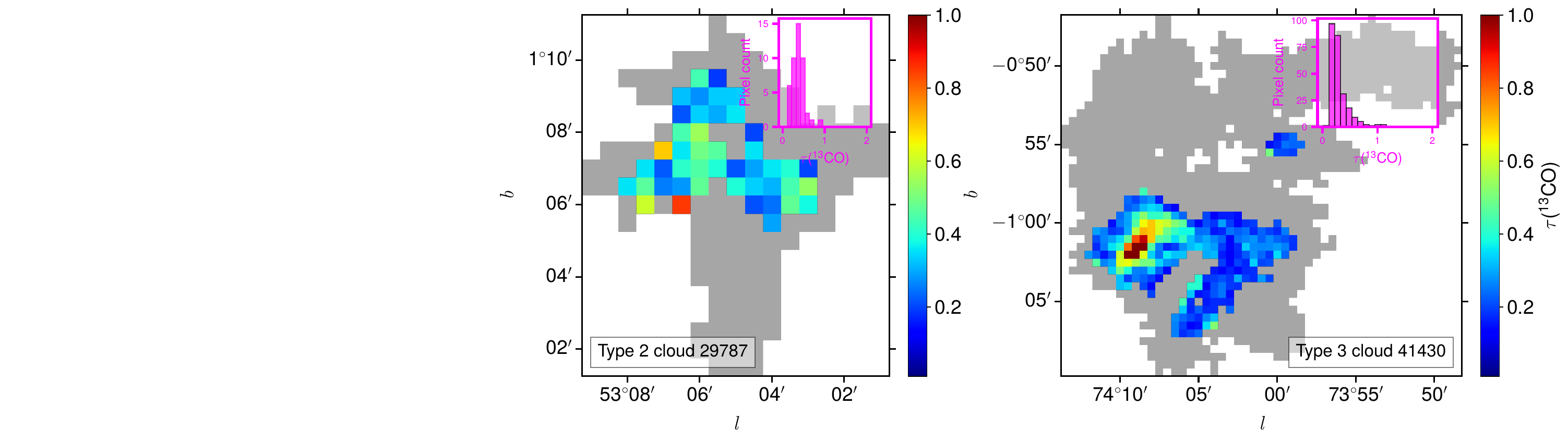}{0.95\textwidth}{} } 
\gridline{\fig{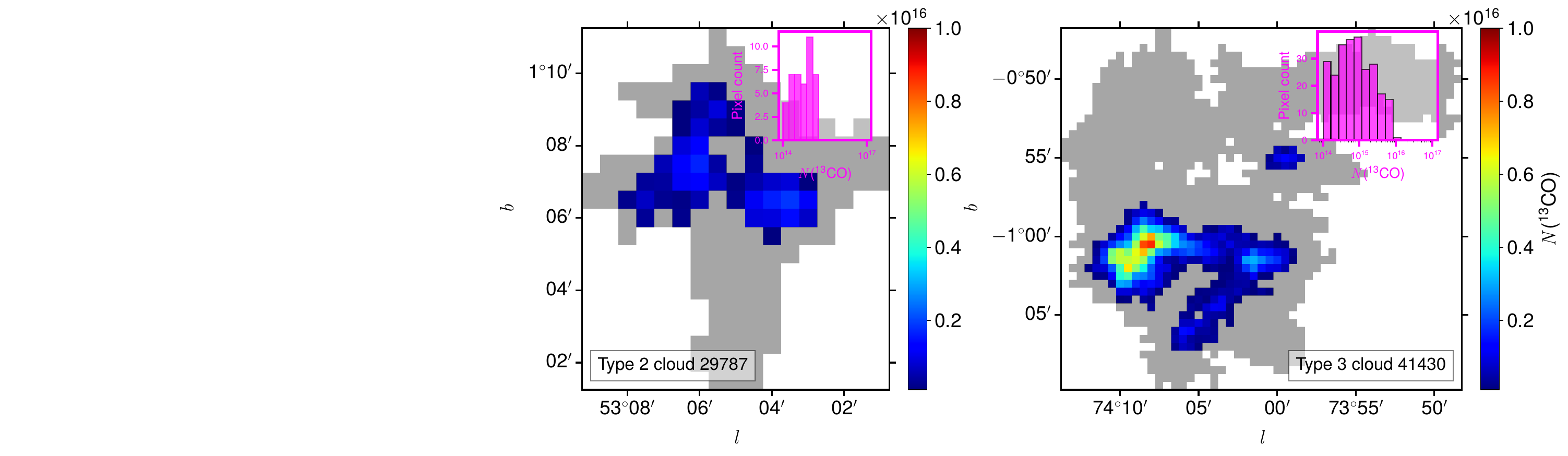}{0.95\textwidth}{} } 

\caption{Example maps of \coss\ optical depth (top row) and \coss\ column density (bottom row) for two cloud types. The left column, corresponding to Type~1 clouds, is left blank because \coss\ is not detected. The middle and right columns show Type~2 and Type~3 clouds, respectively.  The gray background indicates the area of \cofs\ emission.   \label{fig:tau13img} }

\end{figure*}
 
 \begin{figure*} 

\gridline{\fig{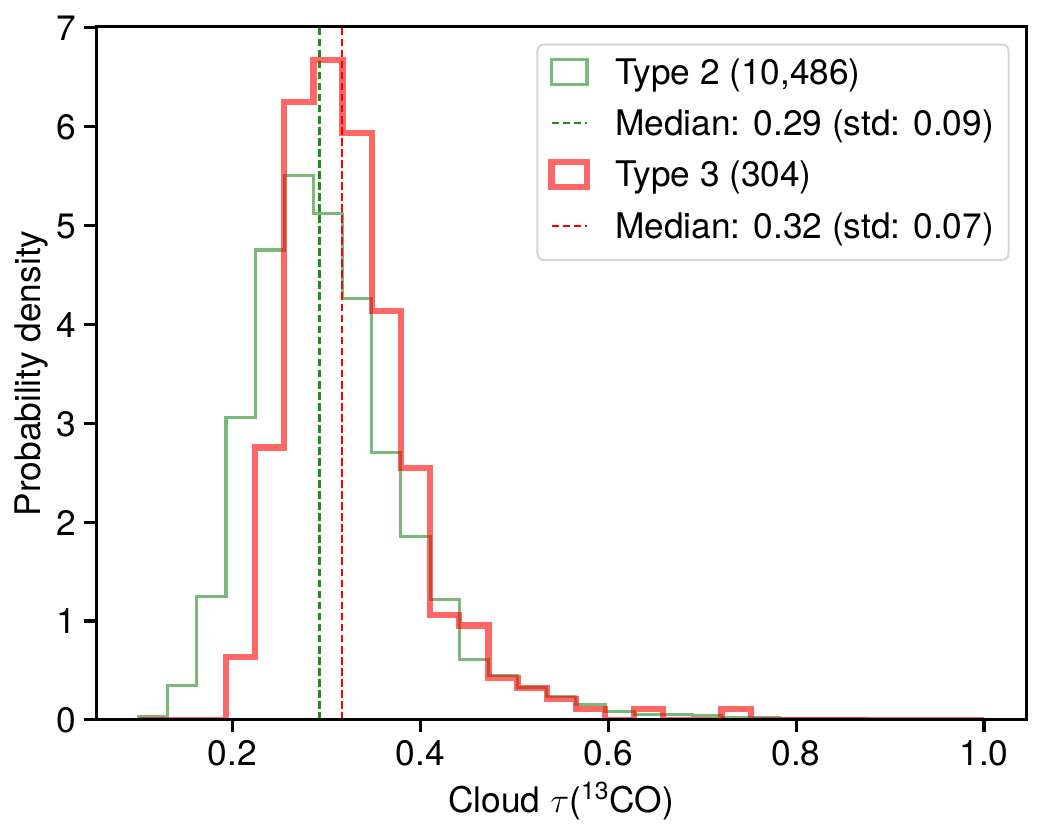}{0.42\textwidth}{} \fig{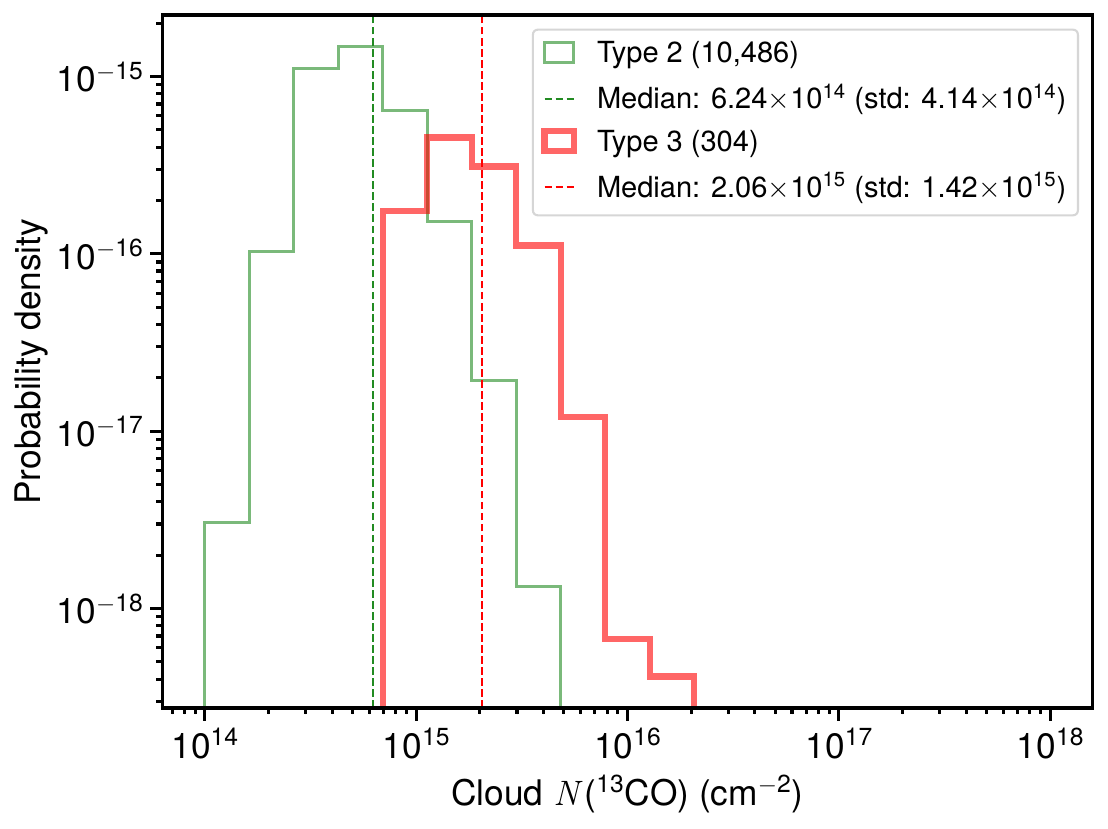}{0.45\textwidth}{} }

\caption{Distributions of \coss\ optical depth (left) and $N$(\coss) (right) for Type~2 (green) and Type~3 (red) clouds. Compared with Type~2 clouds, Type~3 clouds show a more pronounced shift toward higher $N$(\coss), whereas the shift in \coss\ optical depth is relatively small. The \coss\ optical depth and column density characterize only the regions where \coss\ emission is detected, rather than the entire cloud.  \label{fig:tau13stat} }
\end{figure*}

\subsection{Optical Depth Estimates} 
 
Optical depth is generally coupled to the excitation temperature and cannot be determined independently from a single spectral line. In practice, an optically thick transition is often used to estimate the excitation temperature, which is then adopted for an optically thinner transition under the assumption of local thermodynamic equilibrium (LTE).

\subsubsection{Optical Depth of \coss}

 \coss\ optical depth has been studied in individual regions of the Milky Way \citep[e.g.,][]{2014A&A...564A..68S,2021A&A...654A.144B}, and low optical depths have generally been reported for \coss\ in different environments. However, a systematic characterization based on a large, homogeneous sample is still lacking. In this work, we revisit the \coss\ optical depth using the MWISP DR1 data.   We emphasize that the properties derived from isotopologue lines characterize only regions where the corresponding isotopologue emission is detected, rather than the entire cloud.

The \coss\ optical depth is derived under the assumption of LTE, i.e., assuming that \cofs\ and \coss\ share the same excitation temperature. Neglecting beam filling   effects, the optical depth \citep{2008ApJ...679..481P} is given by 
\begin{equation}\label{equ:tau13}
\tau(^{13}\rm CO) = -\ln[ 1- \frac{\mathit T_{\rm mb}(^{13}\rm CO)/5.29}{1/(e^{5.29/\mathit T_{\rm ex} } -1 ) -0.17 } ],
\end{equation}
where $T_{\rm mb}(^{13}\rm CO)$  is usually taken as the peak brightness temperature in the \coss\ spectrum when evaluating $\tau(^{13}\rm CO)$.

Example maps of $\tau(^{13}\rm CO)$ for a Type~2 and a Type~3 cloud are shown in Figure~\ref{fig:tau13img}, while the distribution of $\tau(^{13}\rm CO)$ across the full cloud sample is compared in Figure~\ref{fig:tau13stat}. The maps show that $\tau(^{13}\rm CO)$ is generally low, with localized regions of enhanced optical depth.  Type~3 clouds exhibit marginally higher $\tau(^{13}\rm CO)$ values than Type~2 clouds, but the two distributions remain broadly comparable.

\subsubsection{Optical Depth of \cots}
\cots\ is particularly useful for molecular cloud studies because of its relatively low optical depth \citep{2014A&A...564A..68S} and its ability to probe high-density, star-forming regions \citep[e.g.,][]{1997ApJ...491..615G}. In very dense environments, its abundance can be affected by molecular depletion \citep[e.g.,][]{1999A&A...342..257K,2026A&A...705A..72C}, becoming significant at visual extinctions of $A_V \gtrsim 15$ mag \citep{1994ApJ...429..694L}. By comparison, \coss\ is more susceptible to depletion, which typically becomes significant at lower extinctions ($A_V \gtrsim$ 3–5 mag) \citep{1994ApJ...429..694L}.

The large-scale \cots\ map provided by MWISP DR1, with a spatial resolution of $\sim$50\arcsec, enables a systematic statistical study of \cots\ properties. Assuming a beam filling factor of unity and LTE, i.e., $T_{\rm ex}$(\cots)=$T_{\rm ex}$(\cofs), the optical depth and column density of \cots\ can be derived using the same formalism as for \coss, with slightly different molecular constants \citep[e.g.,][]{2010ApJ...712L.116P,2018A&A...612A.117A}. The optical depth of \cots\ \citep{2023AJ....166..121W} is given by 
\begin{equation}\label{equ:tau18}
\tau(\rm C^{18}O) = -\ln[ 1- \frac{\mathit T_{\rm max}(\rm C^{18}O)/5.27}{1/(e^{5.27/\mathit T_{\rm ex} } -1 ) -0.16 } ],
\end{equation}
where $T_{\rm max}(\rm C^{18}O)$ is the peak brightness temperature of the \cots\ spectrum.

 The map of $\tau(\mathrm{C}^{18}\mathrm{O})$ for a representative Type~3 cloud (index 41430) is shown in Figure~\ref{fig:c18oimg}, while the distribution for all Type~3 clouds is presented in Figure~\ref{fig:c18odis}. The \cots\ emission region is more compact than that of \coss\ and has a lower optical depth on average. These results are consistent with \cots\ being the most optically thin of the three CO isotopologues.

\subsection{ Column Density Estimates }

Measurements of column density are fundamental to  molecular cloud studies,  with applications including mass estimation \citep[e.g.,][]{1998ApJS..117..387K,2016AJ....152..117Y} and turbulence analyses \citep[e.g.,][]{2022ApJS..262...16M,2023MNRAS.523.1373M}. In this statistical analysis, we use the \coss\ column density directly, without converting it to H$_2$ column density.  Such a conversion requires additional assumptions about the CO abundance and calibration, introducing systematic uncertainties \citep[e.g.,][]{2009ApJ...692...91G,2013MNRAS.431.1296R}.

Without adopting the optically thin approximation , the column density of \coss\ \citep{1997ApJ...476..781B} is given by 
\begin{equation}\label{equ:N13}
N(^{13}\rm CO) = 2.42\times10^{14} \frac{\mathit T_{\rm ex} + 0.88 }{1-e^{-5.29/\mathit T_{\rm ex}} } \mathrm \int \tau_\mathit v(^{13}\rm CO) \mathit d\mathit v \ cm^{-2},
\end{equation}
where $\tau_\mathit v(^{13}\rm CO)$ is calculated for each velocity channel using Equation \ref{equ:tau13}.

Maps and statistical distributions of \coss\ column density are shown in Figures \ref{fig:tau13img} and \ref{fig:tau13stat}, respectively. The column densities of Type~3 clouds are significantly higher than those of Type~2 clouds. The uncertainties in $N(^{13}\mathrm{CO})$ are estimated using standard error propagation and do not include systematic contributions associated with the LTE assumption, which may dominate the total uncertainty. For example, \citet{2013MNRAS.431.1296R} showed that a 5~K change in $T_{\rm ex}$ can induce a relative error of $\sim30\%$ in $N(^{13}\rm CO)$. Similarly, \citet{2009ApJ...699.1092H} reported column density uncertainties of 10\%–40\% associated with the LTE assumption.

The column density of \cots\ \citep{2023AJ....166..121W} is given by
\begin{equation}\label{equ:N18}
N(\rm C^{18}\rm O) = 2.42\times10^{14} \frac{\mathit T_{\rm ex} + 0.88 }{1-e^{ -5.27/\mathit T_{\rm ex}} } \mathrm \int \tau_\mathit v(\rm C^{18}\rm O) \mathit d\mathit v \ cm^{-2},
\end{equation}
where $\tau_\mathit v(\rm C^{18}\rm O)$ is calculated from Equation \ref{equ:tau18} for each velocity channel of the spectrum.

\begin{figure*} 
 
\gridline{\fig{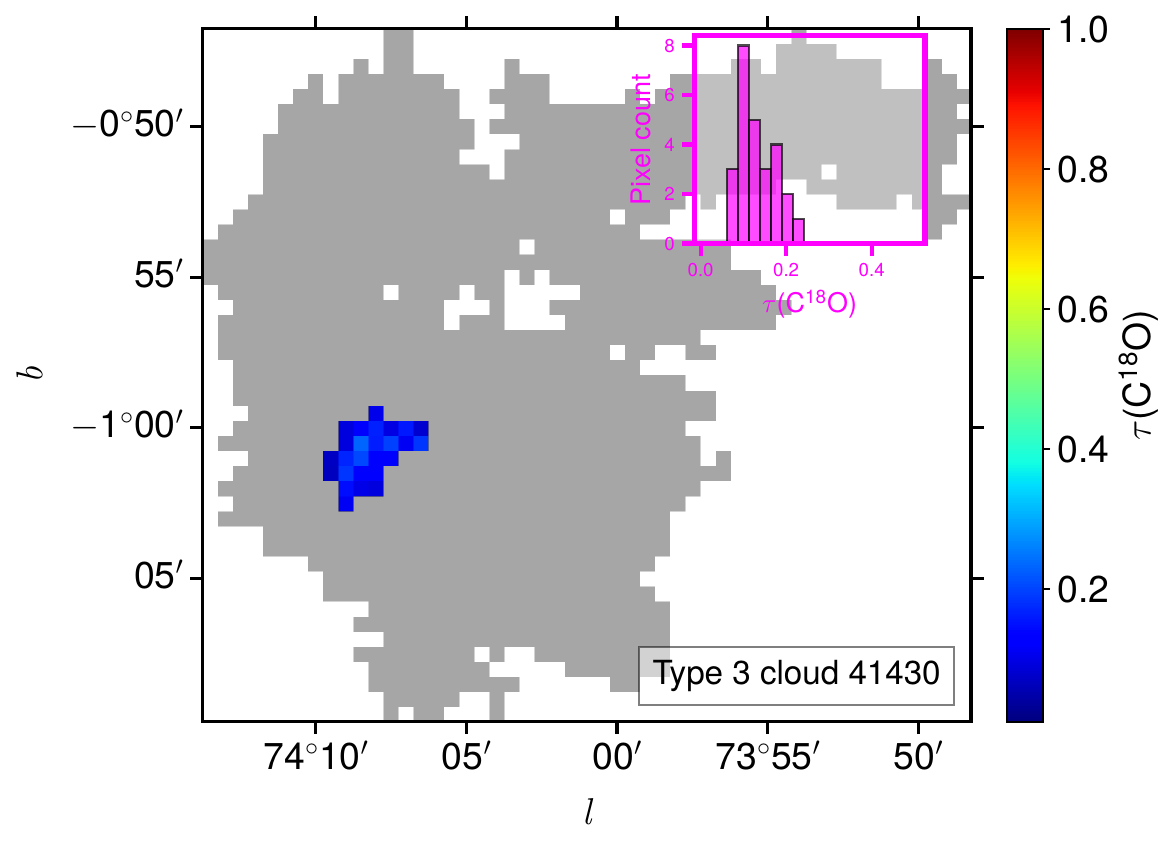}{0.4\textwidth}{} \fig{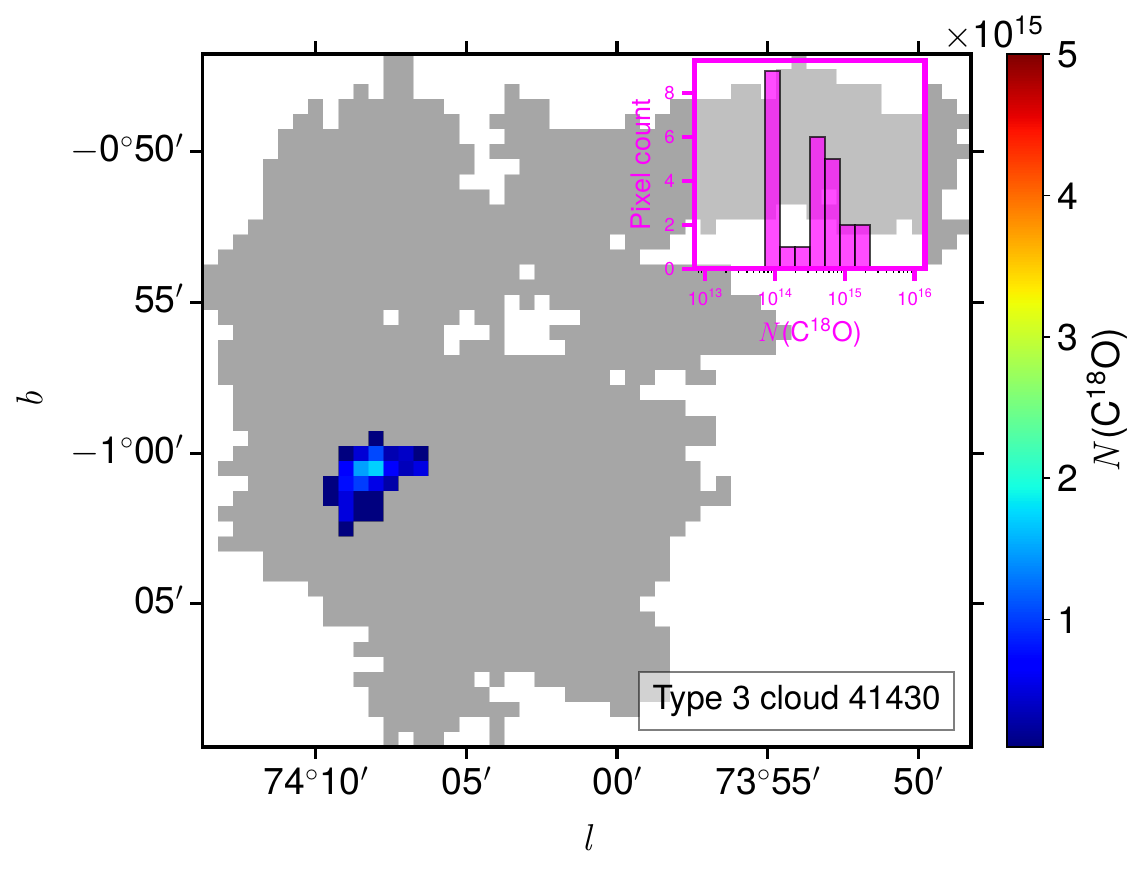}{0.4\textwidth}{} }

\caption{Maps of \cots\ optical depth (left) and \cots\ column density (right) for a Type~3 cloud (index 41430). The gray background indicates the area of \cofs\ emission. The \cots\  area is significantly smaller than those of \cofs\ and \coss. \label{fig:c18oimg} }
\end{figure*}

\begin{figure*} 
 
\gridline{\fig{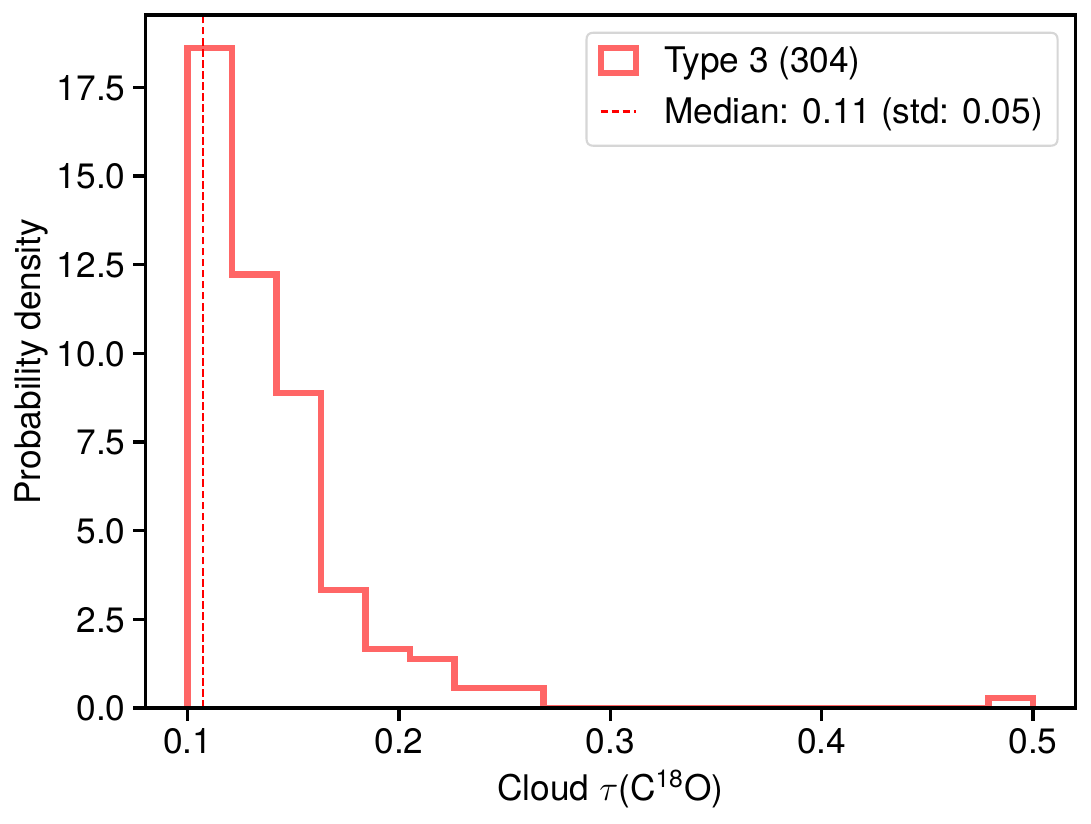}{0.4\textwidth}{} \fig{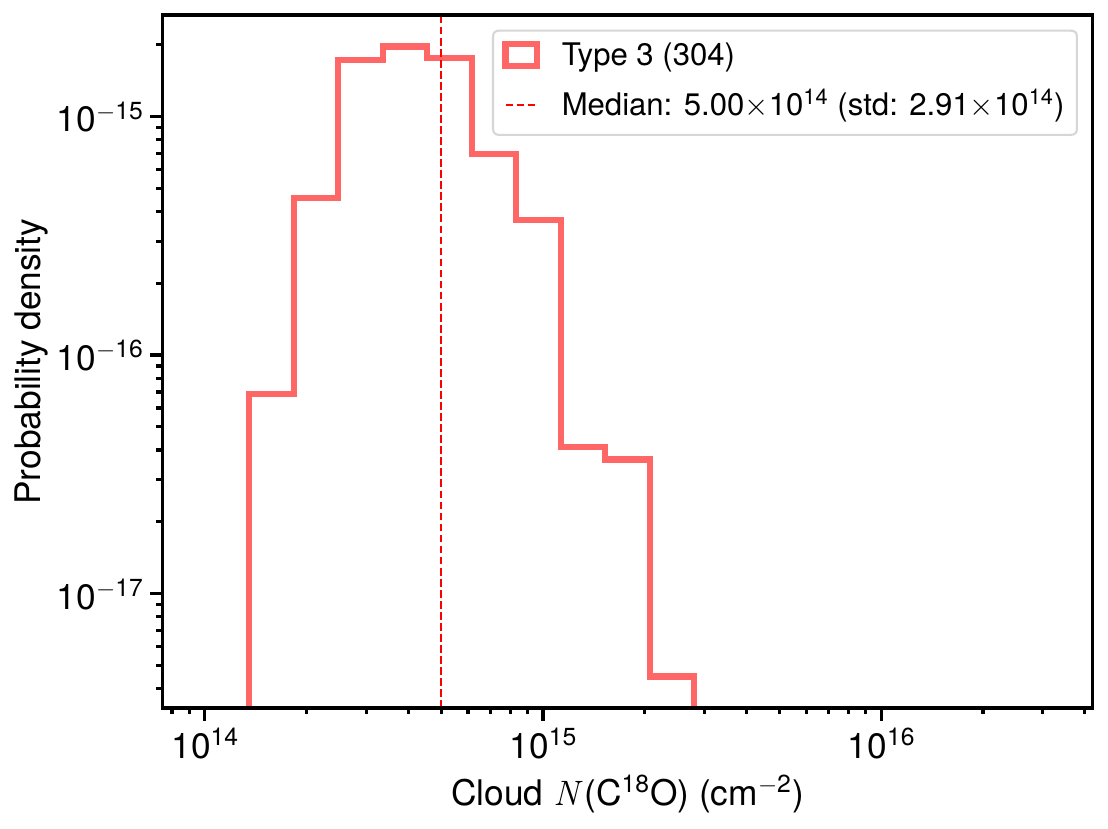}{0.4\textwidth}{} }

\caption{ Distributions of optical depth (left) and column density (right) of \cots\ for  Type~3 clouds.   The \cots\ optical depth and column density characterize only the regions where \cots\ emission is detected, rather than the entire cloud. The median values of $\tau$(C$^{18}$O) and $N(\mathrm C^{18}\mathrm{O})$ are both significantly lower than  those of \coss. \label{fig:c18odis} }
\end{figure*}

The map of $N(\mathrm{C}^{18}\mathrm{O})$ and its distribution across Type~3 clouds are shown in Figures~\ref{fig:c18oimg} and \ref{fig:c18odis}, respectively. Across Type 3 clouds, $N(\mathrm{C}^{18}\mathrm{O})$ is substantially lower than $N(^{13}\mathrm{CO})$, and the ratio ($N(\mathrm{C}^{18}\mathrm{O})/N(^{13}\mathrm{CO})$) is about 0.2.

 Table~\ref{Tab:summaryprop} summarizes the statistics of the derived excitation temperature, optical depth, and column density based on cloud-averaged quantities. Medians and corresponding 1$\sigma$ intervals are reported. The full dataset of measured properties for all 103,517 molecular clouds, including the machine-readable table used in this analysis, is publicly available through the ScienceDB repository (doi: 10.57760/sciencedb.28684; private link: https://www.scidb.cn/en/anonymous/TkpubXUy).

\begin{deluxetable*}{c|c|c|c}
\tablecaption{Summary of  derived cloud parameters \label{Tab:summaryprop}}
\tablehead{
   Cloud type\tablenotemark{a}   & \colhead{Type 1} & \colhead{Type 2} & \colhead{Type 3}
} 
\startdata
 \makecell{ $T_{\rm ex}$\\(K)}     &    4.70$^{+0.29}_{-0.23}$  &  5.52$^{+0.61}_{-0.40}$  &   6.92$^{+1.23}_{-0.83}$  \\
\hline
 \makecell{ $\tau$($^{13}$CO)}     & --  &   0.29$^{+0.09}_{-0.06}$   &   0.32$^{+0.07}_{-0.05}$    \\ 
\hline 
\begin{tabular}{c} 
$N(^{13}\mathrm{CO})$\\
(cm$^{-2}$)
\end{tabular}    & --  &   $(6.24^{+4.28}_{-2.17})\times10^{14}$  &   $(2.06^{+1.53}_{-0.72})\times10^{15}$  \\
\hline
 \makecell{ $\tau$(C$^{18}$O)}     & --  &  --  &   0.11$^{+0.04}_{-0.04}$    \\
\hline
   \begin{tabular}{c} 
$N(\mathrm C^{18}\mathrm{O})$\\
(cm$^{-2}$)
\end{tabular}     & --  &  --  &   $(5.00^{+3.07}_{-1.71})\times10^{14}$  \\
\hline
\enddata  
\tablenotetext{a}{For each cloud type, we compute the median and the  1$\sigma$ interval (16th–84th percentiles).} 
\end{deluxetable*}

\begin{figure*}

\gridline{\fig{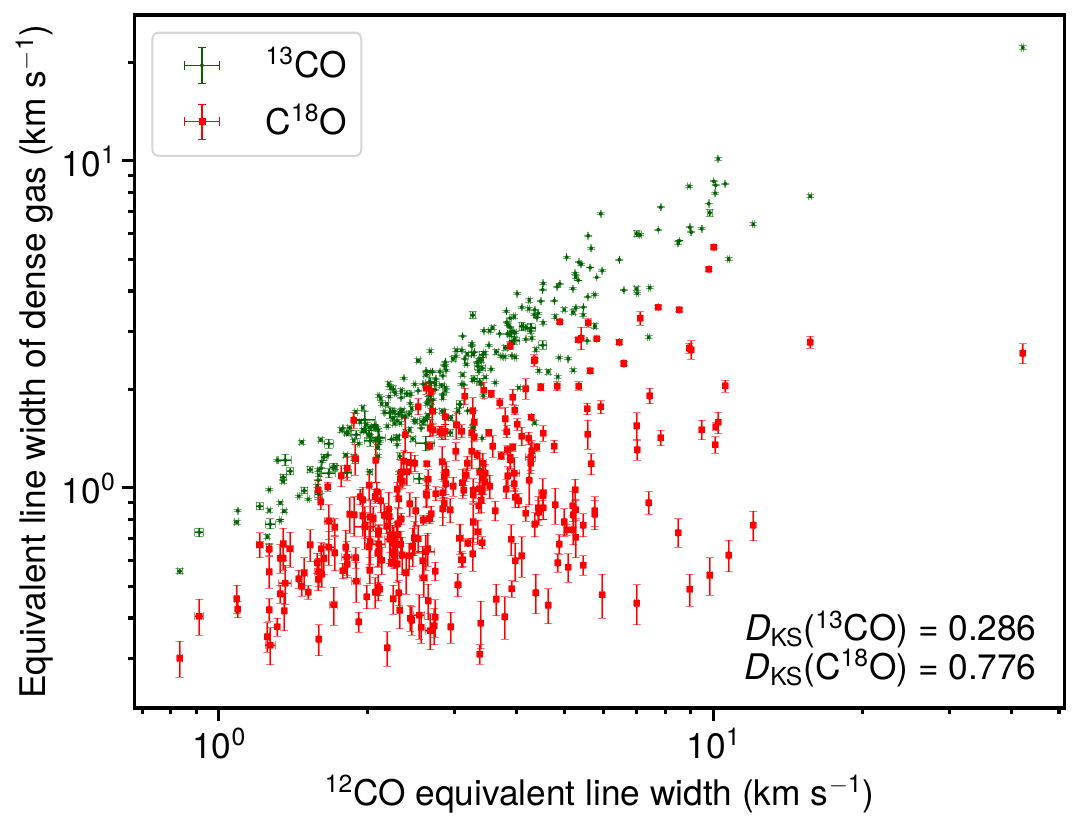}{0.45\textwidth}{(a)}  \fig{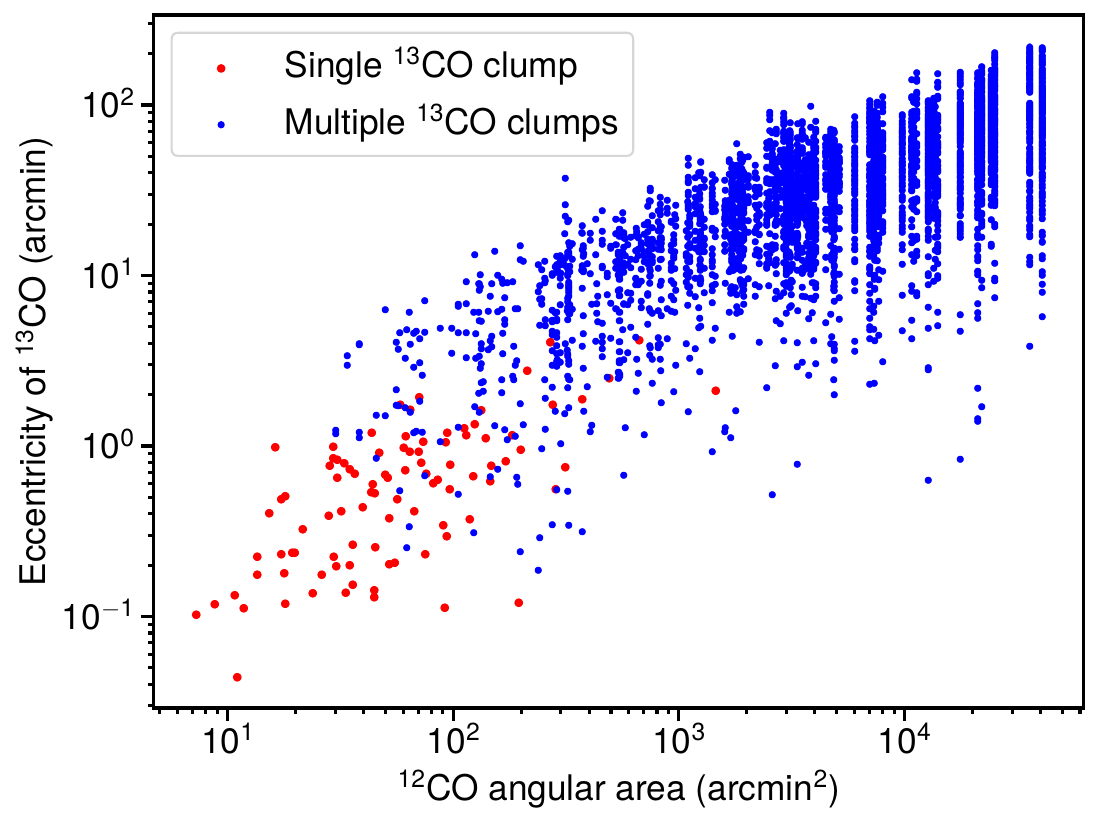}{0.45\textwidth}{(b)} }  
 
\caption{ Distributions of (a) the equivalent line width and (b) eccentricity. Uncertainties in the equivalent line width are estimated by standard error propagation based on uncertainties in the brightness temperature. The eccentricity is defined as the separation between centroids of \coss\ clumps and \cofs\ emission. Clumps in single-clump clouds are marked in red.   The two-sample Kolmogorov--Smirnov (K-S) distances are $D_{\mathrm{KS}}=0.286$ for $^{13}\mathrm{CO}$ and $D_{\mathrm{KS}}=0.776$ for C$^{18}$O, indicating that the $^{13}\mathrm{CO}$ line-width distribution is more similar to that of $^{12}\mathrm{CO}$, whereas the C$^{18}$O distribution differs from that of $^{12}\mathrm{CO}$ substantially. \label{fig:denselw} }
\end{figure*}

 \begin{figure*} 
\gridline{\fig{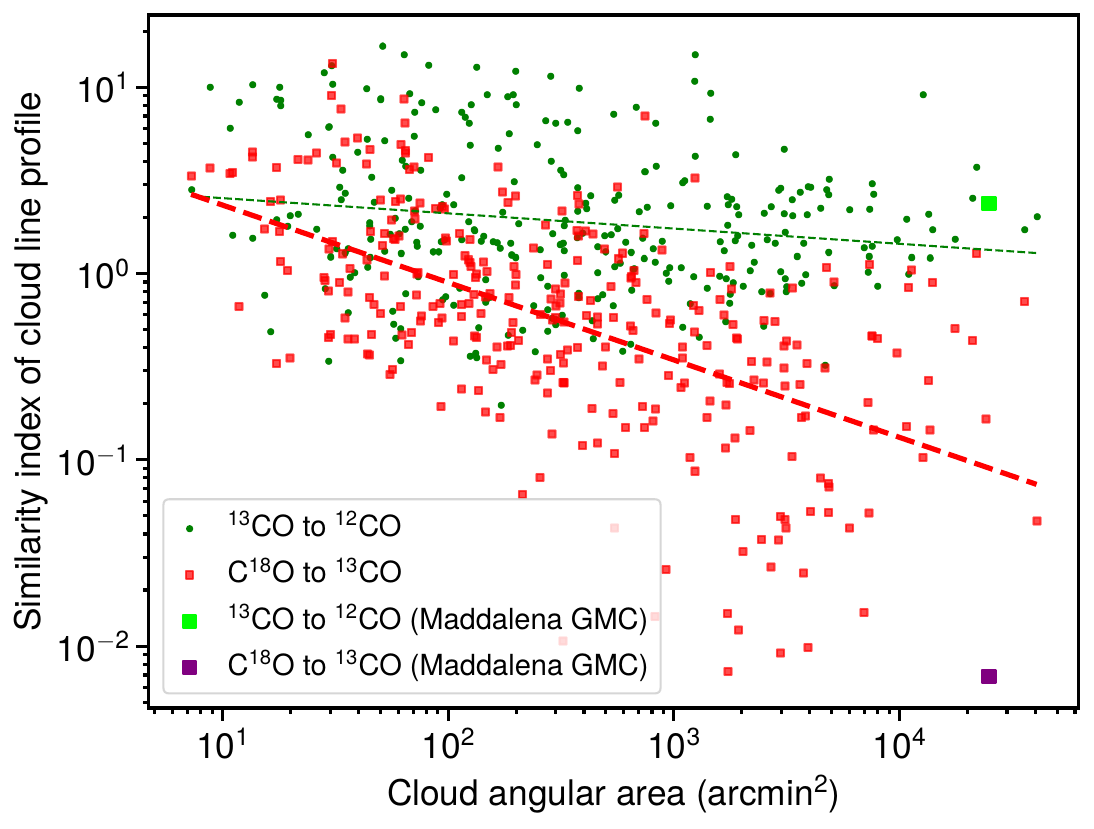}{0.45\textwidth}{(a)}  \fig{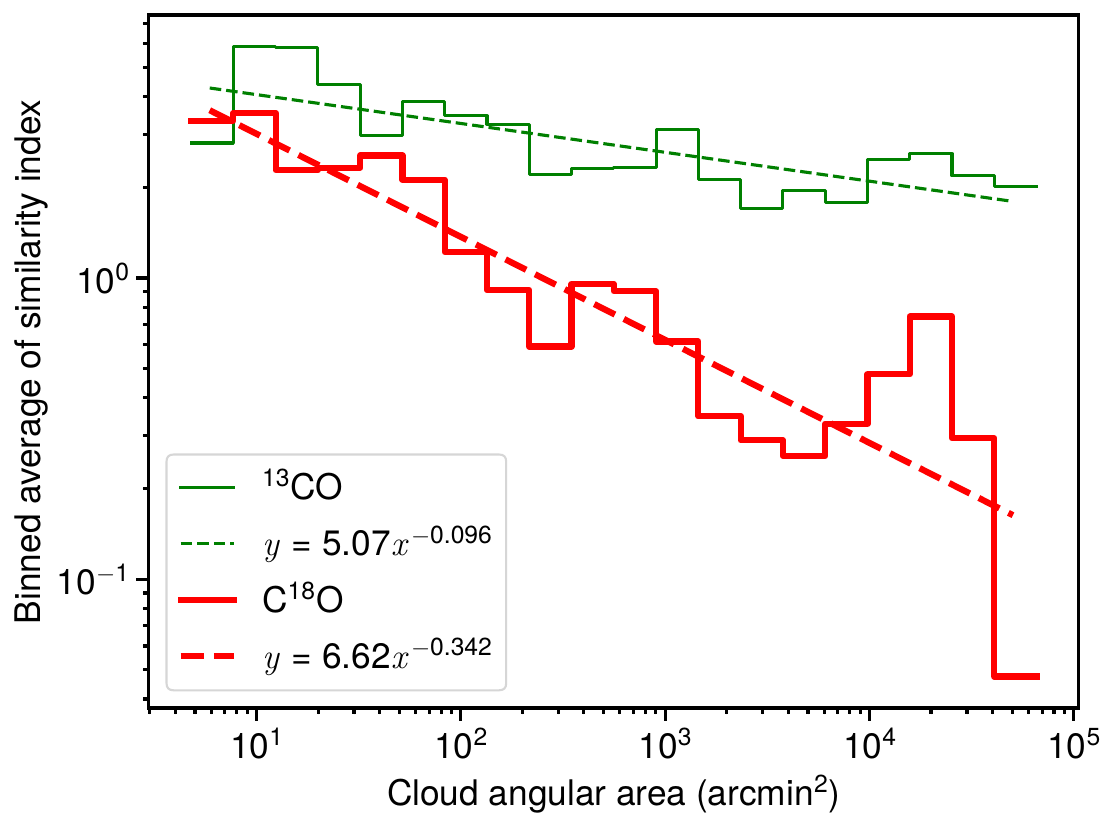}{0.45\textwidth}{(b)} }  

\caption{Relationship between cloud \cofs\ angular area and the similarity indices  based on cloud-averaged line profiles. The reference spectra for \coss\ and \cots\ are \cofs\ and \coss, respectively. As an individual case, we highlight the similarity indices of the Maddalena GMC with distinctive colors. The right panel shows the binned mean similarity indices for clouds within each area range. The similarity index of \cots\ decreases more rapidly with increasing area than that of \coss. See Appendix \ref{sec:similarity} for the definition of similarity index. \label{fig:similarity} }
\end{figure*}

\section{Properties of molecular gas clumps and cores  }
\label{sec:dense}

In this section, we examine the properties of clumps and cores  by analyzing their spatial distribution and spectral shape. The effective critical densities \citep[e.g.,][]{2019ApJ...885...19Y} of the three CO transitions are approximately 10$^2$, 10$^3$, and 10$^4$ cm$^{-3}$ for \cofs, \coss, and \cots, respectively. We therefore use  \coss\ and \cots\ as  tracers of progressively denser gas, and compare their distributions with that of the lower-density component traced by \cofs. Type~3 clouds, in which all three CO lines are detected, provide an ideal sample for this analysis.

\subsection{The Equivalent Line Width}

We first compare the velocity structures of CO isotopologue emission  across cloud regions. Because CO spectra of molecular clouds are often non-Gaussian, we adopt a geometric measure of the velocity structure, the equivalent line width ($\Delta V_{\rm equivalent}$),  derived from the cloud-averaged spectra. Specifically, $\Delta V_{\rm equivalent}$ is defined as the width of a  rectangle whose height equals the peak intensity and whose area equals the integrated intensity of the cloud-averaged spectrum.

Figure~\ref{fig:denselw} presents the distribution of $\Delta V_{\rm equivalent}$ for \coss\ and \cots\ against  \cofs\ in Type 3 clouds. The \coss\ gas shows a strong correlation with the lower-density component traced by \cofs, whereas the \cots\ emission exhibits substantial scatter, partly due to its lower signal-to-noise ratio (SNR). However, SNR alone cannot fully explain the large dispersion of \cots, and some large molecular clouds, such as the Maddalena GMC \citep{1985ApJ...294..231M}, indeed contain small amounts of \cots\ gas.

 The $\Delta V_{\rm equivalent}$ scaling relation indicates different kinematic behaviors of \coss\ and \cots. The \coss\ gas appears to inherit much of the velocity structure of the lower-density component, whereas the formation of \cots\ gas may follow a different path.  The difference between their line-width distributions is quantified by the Kolmogorov--Smirnov (K--S) distance (Figure~\ref{fig:denselw}), which is smaller for \coss\ ($D_{\rm KS}=0.286$) than for \cots\ ($D_{\rm KS}=0.776$), indicating that the \coss\ line-width distribution is more similar to that of the lower-density component.

\subsection{Centroid Offset Between Isotopologue Emissions}
 
In addition to the equivalent line width, the spatial distribution provides further insight into the formation pathways of  clumps and cores. As a first-order characterization, we define the eccentricity  as the offset between the centroids of the \cofs\  gas and those of the  associated clumps and cores. The centroids are computed from integrated intensity maps as the intensity-weighted mean Galactic coordinates of cloud pixels. See Appendix \ref{sec:centroid} for details.

Figure~\ref{fig:denselw} shows the eccentricity distribution of \coss\ clumps relative to the corresponding \cofs\ emission. The \cots\ cores are excluded due to their low SNR. The eccentricity of \coss\ clumps exhibits a linear scaling relation with cloud angular size in logarithmic space. The systematically larger offsets in larger clouds suggest that  clumps and cores are  generally not centrally concentrated within the parent molecular cloud,  ndicating that the spatial distribution of clumps and cores is more complex than expected in a simple, centrally concentrated collapse scenario. This may be consistent with global hierarchical collapse \citep[GHC;][]{2019MNRAS.490.3061V}, in which non-homologous collapses occur at different spatial scales. In this scenario, the collapse in the inner regions may deviate from that in the outer regions, as smaller-scale collapses begin later but proceed on shorter timescales than larger-scale ones.

\subsection{Similarity Between Isotopologue Line Profiles}
\label{sec:sim}

In addition to the equivalent line width and eccentricity defined above, the shape of line profiles provides further information on the formation and evolution of  clumps and cores. Although  various metrics have been developed to quantify spectral similarity, many are not specifically designed to capture localized, channel-by-channel variations in noisy spectra. We therefore define a new metric, Channel-wise Windowed Spectral Similarity (CWSS), to quantify line-profile similarity and characterize the kinematic relationship between  clumps and cores and their lower-density environment.

The CWSS quantifies the localized intensity distribution around each velocity channel within a velocity window of 2~km~s$^{-1}$ (i.e., a radius of 1 \kms) and evaluates the resulting similarity across the velocity range under consideration. In our similarity analysis, the reference profiles are taken to be \cofs\ for \coss, and \coss\ for \cots. A detailed description of CWSS is provided in Appendix~\ref{sec:similarity}.

The results are shown in Figure~\ref{fig:similarity}. First, the similarity indices of \cots\ are systematically lower than those of \coss. Since \cots\ traces denser regions than \coss, this trend suggests a systematic change in spectral structure with increasing gas density. Second, the similarity indices of both \coss\ and \cots\ decrease with cloud area. Together with the increasing centroid offsets of \coss\ clumps, these trends suggest that  clumps and cores become progressively more spatially and kinematically distinct from the surrounding lower-density material in larger clouds.

\section{Discussion}
\label{sec:discussion}
\subsection{Measurement Uncertainties in Excitation Temperature, Optical Depth and Column Density}

For each derived quantity, the uncertainty is estimated using standard error propagation. Specifically, the uncertainties are calculated from partial derivatives with respect to the CO brightness temperatures, and detailed formulas are provided in Appendix \ref{sec:formulaerror}. The uncertainties in angular area, velocity dispersion, and \cofs\ flux are adopted directly from \citet{2026ApJS..282...65Y}. In this section, we focus on the uncertainties in excitation temperature, optical depth, and column density.

\begin{figure*}
\centering
 \includegraphics[scale=0.35]{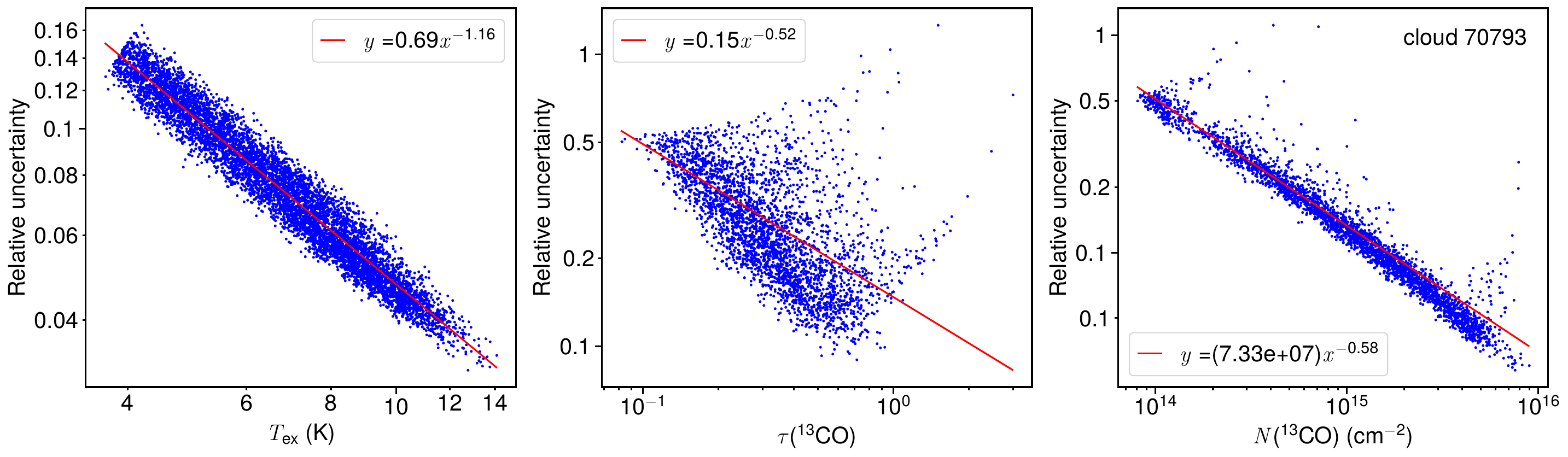} 
 \caption{Relative uncertainties in pixel-wise  \tex\ (left), $\tau(^{13}\rm CO)$ (middle), and $N(^{13}\rm CO)$ (right) for a Type 3 cloud (index 70793). Both axes are shown on logarithmic scales, and the red lines show the power-law fits. \label{fig:relativeuncertainty}}  
\end{figure*}

\begin{figure*}
\centering
  \includegraphics[scale=0.35]{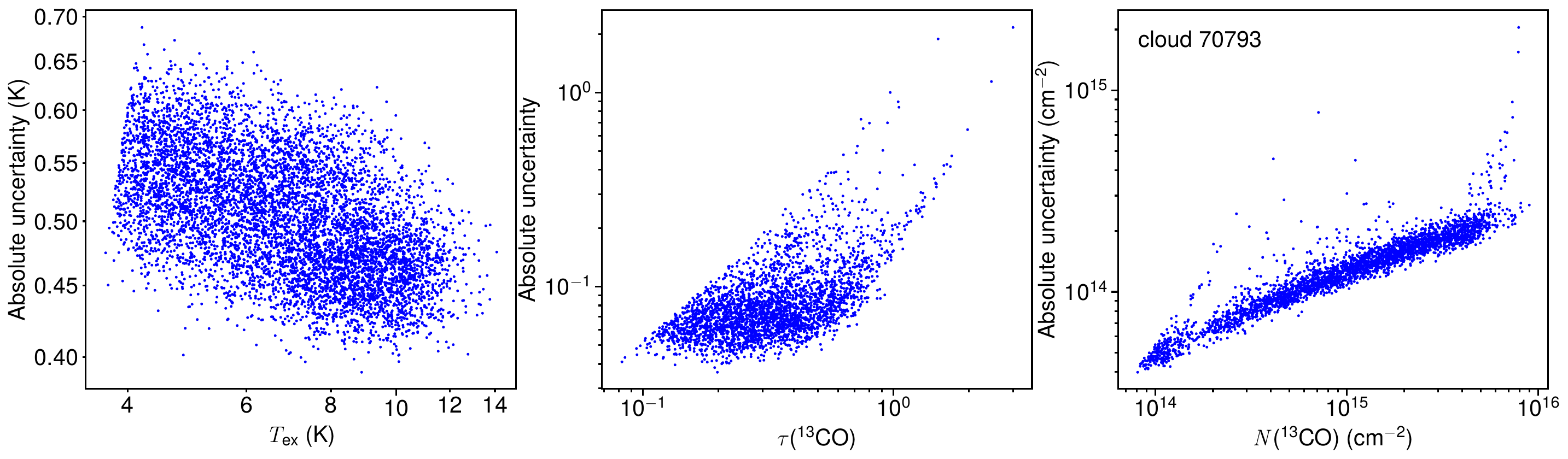} 
    \caption{Absolute uncertainties in pixel-wise \tex\ (left), $\tau(^{13}\rm CO)$ (middle), and $N(^{13}\rm CO)$ (right) for a Type 3 cloud (index 70793).  Both axes are shown on logarithmic scales.\label{fig:uncertainty}}  
\end{figure*}

As an example, we present the uncertainty estimates for a Type~3 cloud (index 70793), which has a relatively large  angular area. The relative and absolute uncertainties are shown in Figures \ref{fig:relativeuncertainty} and \ref{fig:uncertainty}, respectively. In logarithmic space, both relative and absolute uncertainties show approximately linear correlations with their corresponding parameters, suggesting underlying power-law relationships. At the low-value end, the relative uncertainties of $\tau(^{13}\mathrm{CO})$ and $N(^{13}\mathrm{CO})$ are about 40\%, reflecting measurement limitations. By contrast, the absolute uncertainty in $T_{\rm ex}$ is close to the brightness-temperature uncertainty, approximately 0.5 K, corresponding to only about 10\% at the low end. Although the relative uncertainties in optical depth and column density decrease with increasing values, their absolute uncertainties increase accordingly.

By averaging the pixel-level relative uncertainties, we estimate the mean relative uncertainty for each cloud property. The median values across clouds are 11\% for $T_{\mathrm{ex}}$ (all clouds), 38\% for $\tau(^{13}\mathrm{CO})$ (Type 2 and Type 3 clouds), 25\% for $N(^{13}\mathrm{CO})$ (Type 2 and Type 3 clouds), 33\% for $\tau(\mathrm{C}^{18}\mathrm{O})$ (Type 3 clouds), and 25\% for $N(\mathrm{C}^{18}\mathrm{O})$ (Type 3 clouds). Simplified three-dimensional simulations performed by \citet{1995A&A...300..890P} suggest that the uncertainty in $N(^{13}\mathrm{CO})$ arising from  the LTE assumption is about 13\%, which is smaller than the values derived in this work. This difference indicates that additional sources of uncertainty, such as measurement errors, may contribute significantly to  practical calculations.

 The assumption of a beam filling factor of unity introduces uncertainties in the derived excitation temperature, optical depth, and column density. We estimate this effect following the method of \citet{2021ApJ...910..109Y}, who investigated the beam filling effect by analyzing the dependence of brightness temperature on beam smoothing. Instead of smoothing the PPV cubes, we apply this approach to two-dimensional integrated-intensity maps for simplicity. By smoothing these maps and extrapolating the mean integrated intensity to  zero smoothing scale, we estimate the beam filling factors. The resulting beam filling factors are approximately 0.7, 0.8, and 0.9 for Type~1, Type~2, and Type~3 clouds, respectively. We therefore approximate the impact of beam filling factors as a 20\% uncertainty in brightness temperature. 
 
 The impact of beam filling factor uncertainty on the derived parameters is evaluated through a Monte Carlo analysis. Assuming a 20\% uncertainty in brightness temperature, we generate random realizations of the \cofs\ and \coss\ brightness temperatures with typical values of 2.19~K and 0.95~K \citep{2026ApJS..282...65Y}, respectively.  From these samples, we compute the distributions of excitation temperature, optical depth, and column density, and estimate their uncertainties from the resulting standard deviations.  For the column density uncertainty, a typical spectrum with a velocity dispersion of 0.35~km~s$^{-1}$ (the median value for \coss\ clumps) is simulated and sampled over 15 velocity channels. The resulting uncertainties in excitation temperature, optical depth, and column density are approximately 10\%, 50\%, and 10\%, respectively.

For the uncertainties reported in this work, we include only measurement errors. These uncertainties indicate that the derived parameter distributions are less reliable at their low-value ends, where the relative errors are large. The reported uncertainties do not account for systematic effects such as departures from LTE, abundance variations, or uncertainties in beam filling factors. Therefore, they should be regarded as lower limits to the total uncertainties.

\subsection{Implications for Cloud Mass Estimates}

Uncertainties in column density directly propagate  into molecular cloud mass estimates. To first order, the cloud mass is proportional to the total column density and the square of the distance \citep[e.g.,][]{2009ApJ...699.1092H}, which is 
\begin{equation}\label{equ:mass} 
M= \frac{\mu m_{\rm H_2}}{X(\rm ^{13}CO)}\it d^2 \sum_i \mathit N_i(\rm ^{13}CO)\it d \rm \Omega,
\end{equation}
 where $d$ is the distance to the molecular cloud, $\mu$ ($\approx$ 1.36) is the helium correction factor, $X({\rm ^{13}CO}) \equiv N({\rm ^{13}CO})/N({\rm H_2})$ is the abundance of \coss\ relative to $\rm H_2$ \citep[e.g.,][]{2011MNRAS.412.1686S}, and $d\Omega$ represents the angular area of each pixel. The index $i$ labels individual pixels within the cloud, and the summation accounts for the contribution from all cloud pixels.

\begin{figure*}

\gridline{\fig{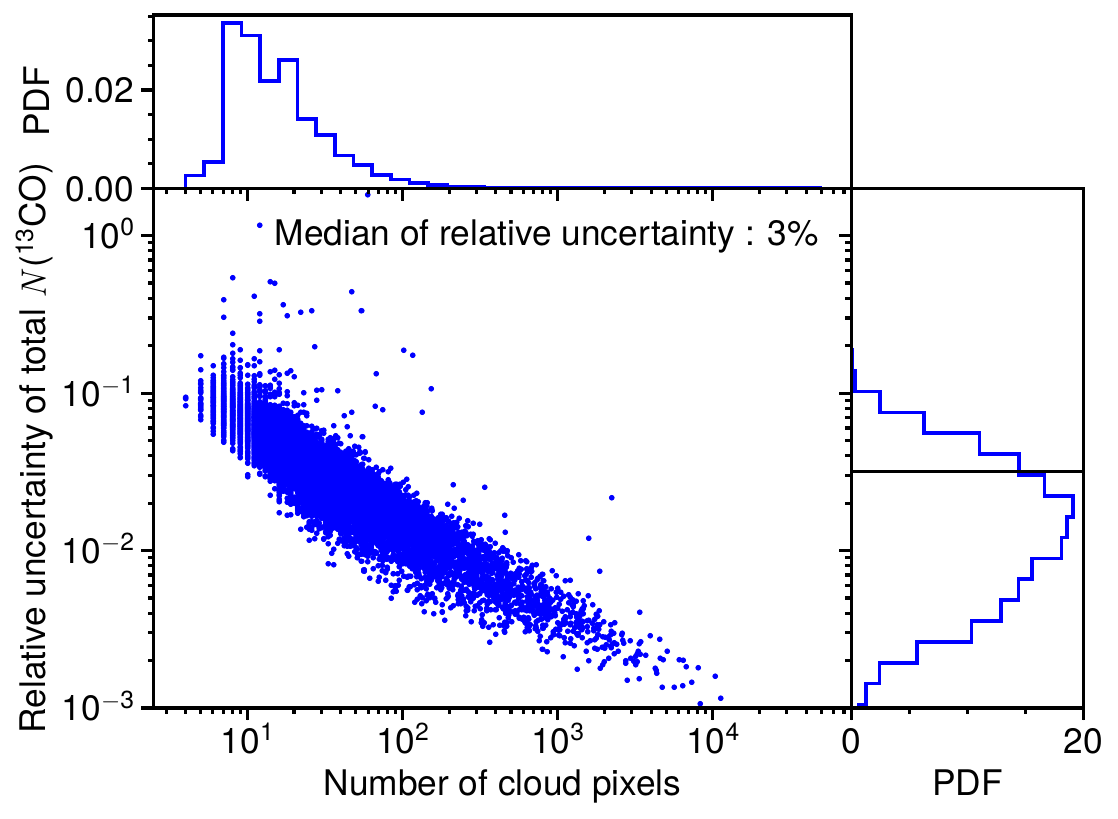}{0.45\textwidth}{}    }

\caption{Distribution of relative uncertainties in the total \coss\ column density for Type 2 clouds. The total \coss\ column density for each cloud is obtained by summing the pixel values over the entire cloud. Histograms of the number of pixels per cloud and the relative uncertainty in $N$(\coss) are also shown.   \label{fig:abundanceerror} }
\end{figure*}

Here we account for four sources of uncertainty: the distance $d$, the total \coss\ column density, the abundance ratio $X(^{13}{\rm CO})$, and the beam filling factor. According to standard error propagation, a 5\% uncertainty in $d$ \citep[e.g.,][]{2019A&A...624A...6Y,2020A&A...633A..51Z} results in a 10\% uncertainty in $d^2$. The distribution of the relative uncertainty in the total $N(^{13}{\rm CO})$ is shown in Figure~\ref{fig:abundanceerror}. The relative uncertainty shows a systematic decrease with increasing number of pixels, with a median value of about 3\%.

The \coss\ abundance, $X(^{13}{\rm CO})$, is difficult to measure directly. However, since MWISP DR1 mapped three CO isotopologue lines,  the dispersion of the \coss-to-\cofs\ flux ratio can be used as a proxy for variations in $X(^{13}{\rm CO})$. Following this approach, we analyze Type~2 clouds and compute the mean and standard deviation of the \coss\ flux relative to \cofs, obtaining values of 0.25 and 0.06, respectively. To ensure a consistent comparison, the \cofs\ flux is measured within the same detection aperture as \coss, rather than over the entire cloud. The observed dispersion of the flux ratio corresponds to an estimated uncertainty of approximately 24\% in $X(^{13}{\rm CO})$.  This uncertainty is comparable to the uncertainty in the  $^{12}$CO-to-H$_2$ conversion factor, which is typically estimated to be of order 30\% \citep{2013ARA&A..51..207B}.

 The effect of the beam filling factor on the mass uncertainty estimate is small. As discussed above, a 20\% uncertainty in the beam filling factor corresponds to a 10\% uncertainty in the column density of individual  pixels. Assuming the beam filling-factor uncertainties are uncorrelated between pixels, the uncertainty in the total column density decreases as $1/\sqrt{N}$, where $N$ is the number of pixels. For a Type 2 cloud with a median size of 38.25 arcmin$^2$ (153 pixels), this corresponds to an uncertainty of approximately 1\% in the total column density. If beam filling-factor uncertainties are instead systematic, their impact on mass estimates may be larger.

The primary sources of mass uncertainty are distance and    CO abundance, resulting in a total uncertainty of approximately 26\%. As noted above, this value should be regarded as a lower limit, since additional systematic effects are not included. Such uncertainties are particularly important for analyses involving virial parameters \citep[e.g.,][]{2013ApJ...779..185K}, where a 26\% uncertainty can blur the distinction between gravitationally bound and unbound clouds.

 \begin{figure*}

\gridline{\fig{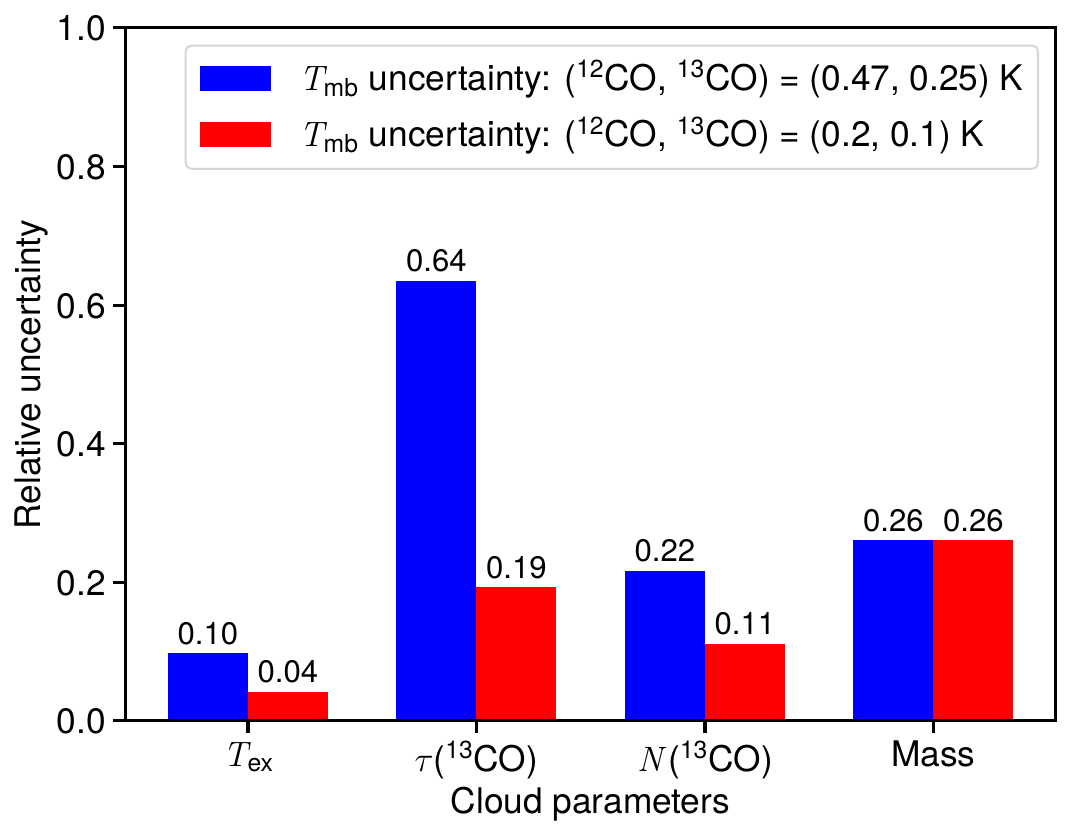}{0.45\textwidth}{}    }

\caption{Comparison of uncertainties between MWISP DR1 (blue) and anticipated higher-sensitivity observations (red). The red bars represent observations with twice the sensitivity of the MWISP survey. Uncertainties in \tex\, $\tau$(\coss), and $N$(\coss)  all decrease significantly, whereas the mass uncertainty remains essentially unchanged.    \label{fig:parasense} }
\end{figure*}

 \subsection{Sensitivity Versus Parameter Uncertainties}  

The uncertainties of the derived parameters are closely linked to the uncertainties in the CO isotopologue brightness temperatures. In MWISP DR1, the rms noise levels  of the brightness temperatures for \cofs, \coss, and \cots\ are  0.47$\pm$0.05 K, 0.25$\pm$0.03 K, and 0.25$\pm$0.03 K, respectively. In this section,  we examine how the uncertainties of the derived parameters respond to improved sensitivity, i.e., reduced brightness temperature uncertainties. Following the method described above for evaluating the effect of the beam filling factor, we estimate the relative uncertainties of cloud parameters under assumptions of $T_{\rm mb}$ uncertainties of 0.2 K for \cofs\ and 0.1 K for \coss,   corresponding to an improvement in sensitivity by a factor of $\sim$2.5.

As shown in Figure~\ref{fig:parasense}, the uncertainties in \tex, optical depth, and column density all decrease with improved sensitivity, with optical depth exhibiting  the largest relative reduction. The decrease is approximately 50\% for the excitation temperature and column density, and about 70\% for the optical depth.

In contrast, the uncertainty in the cloud mass is less sensitive to improvements in spectral noise, consistent with the effect of the beam filling factor. For mass uncertainty estimates, we assume 153 pixels, corresponding to a typical angular area of 38.25 arcmin$^2$ for Type 2 clouds (see Table~\ref{tab:classification}). For this number of pixels, the relative uncertainty in the total column density is reduced by approximately a factor of ten compared with that of an individual pixel, and is therefore small. In practice, however, the uncertainty in the total column density may be slightly  larger due to non-uniform pixel-level uncertainties.  Consequently, to further improve the accuracy of cloud mass estimates, greater efforts should be directed toward more precise distance measurements (particularly for distant clouds) and better constraints on CO abundance.

\subsection{Excitation Temperature of Molecular Clouds}

 In addition to its role in radiative transfer calculations, the excitation temperature provides a useful tracer of the physical conditions within molecular clouds. Many physical and chemical processes in molecular clouds can be traced by, or regulated through, the gas temperature, making accurate temperature measurements essential for studies of molecular cloud evolution. The census of 103,517 clouds allows us to perform a systematic statistical characterization of the   CO excitation temperature.

\begin{figure*}
\centering
  \includegraphics[scale=0.45]{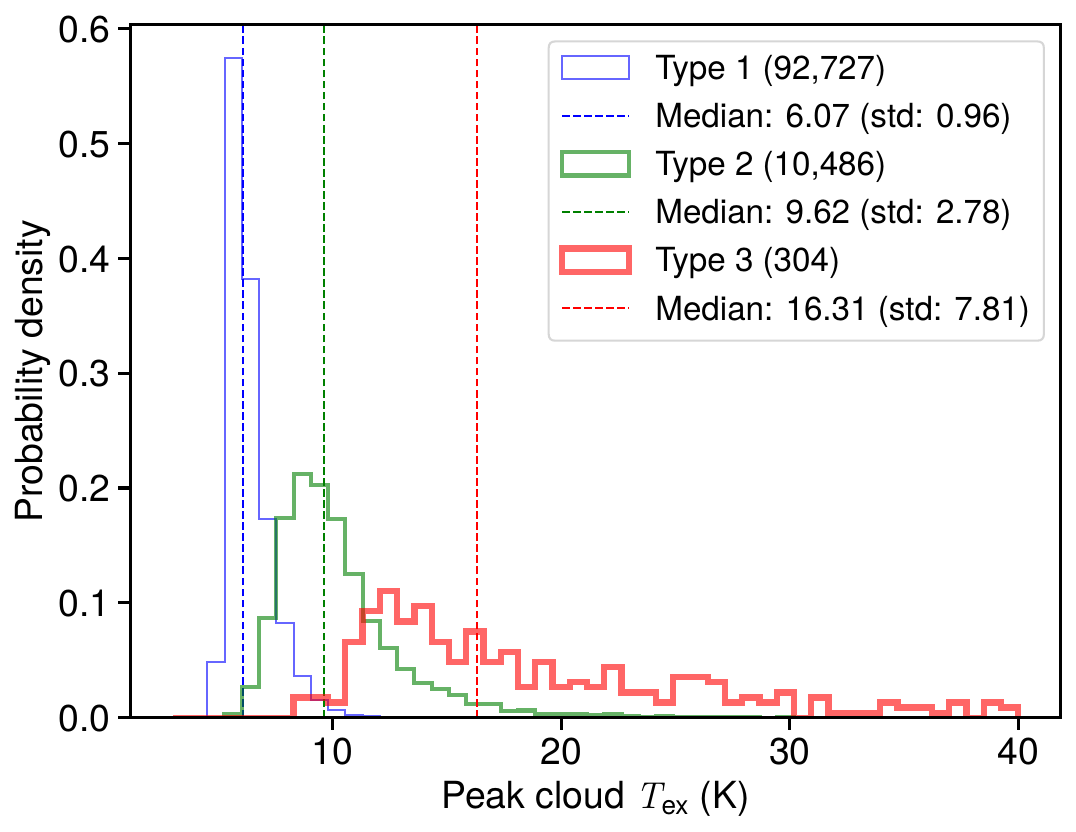}
    \caption{Distributions of the peak $T_{\mathrm{ex}}$ for the three cloud types. The peak $T_{\mathrm{ex}}$ distributions are significantly broader than those of the cloud-averaged  $T_{\mathrm{ex}}$. \label{fig:texpeak}}  
\end{figure*}

The \tex\ distribution shown in Figure \ref{fig:texstat} reveals systematic differences among the three cloud types.  The excitation temperature increases gradually as the gas becomes denser and additional isotopologue lines are detected, and the dispersion in \tex\ correspondingly becomes larger. This trend is more clearly reflected in the peak \tex\ distribution (Figure~\ref{fig:texpeak}), where \tex\ reaches values up to $\sim$40~K in Type~3 clouds.

In contrast, across the $l$–$b$ plane, \tex\ shows no obvious systematic variation. Figure \ref{fig:texstat} indicates that the $T_{\rm ex}$ distributions are similar across Galactic latitude and do not exhibit significant differences between the inner and outer Galaxy.

  \begin{figure*}
\centering
  \includegraphics[scale=0.6]{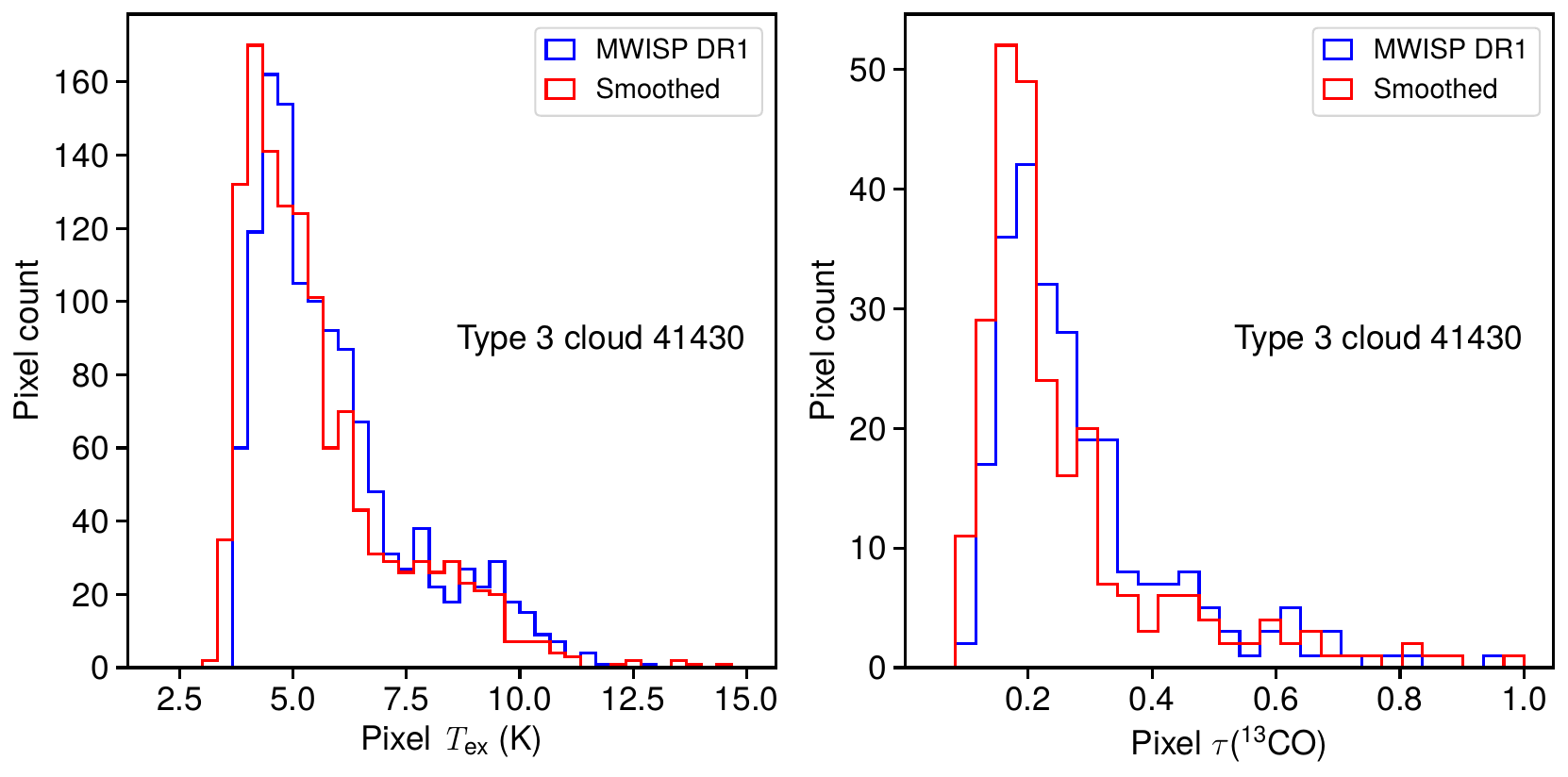}
    \caption{ Comparison of $T_{\mathrm{ex}}$ and $\tau$(\coss) derived from the original MWISP DR1 data (blue) and the smoothed data (red) for a Type 3 cloud (index 41430). This smoothing is performed by averaging each spectrum with its four neighboring spectra.  The larger effective beam size results in a slight decrease in both $T_{\mathrm{ex}}$ and $\tau$(\coss). See Figure~\ref{fig:teximage} for the $T_{\mathrm{ex}}$ images of this cloud.  \label{fig:texdiff}}  
\end{figure*}

The measured \tex\ can also be affected by the observational beam size. To assess this effect, we smooth both \cofs\ and \coss\ spectra at each pixel by averaging each spectrum with those of its four nearest neighboring pixels, thereby approximating observations with lower angular resolution. As shown in Figure \ref{fig:texdiff}, the \tex\ derived from the smoothed spectra is slightly lower. The right panel further shows that increasing the effective beam size for both \cofs\ and \coss\ observations leads to a reduction in the derived $\tau(^{13}\mathrm{CO})$.

\subsection{Correlation Between Cloud Properties}

\begin{figure*} 
 
\gridline{\fig{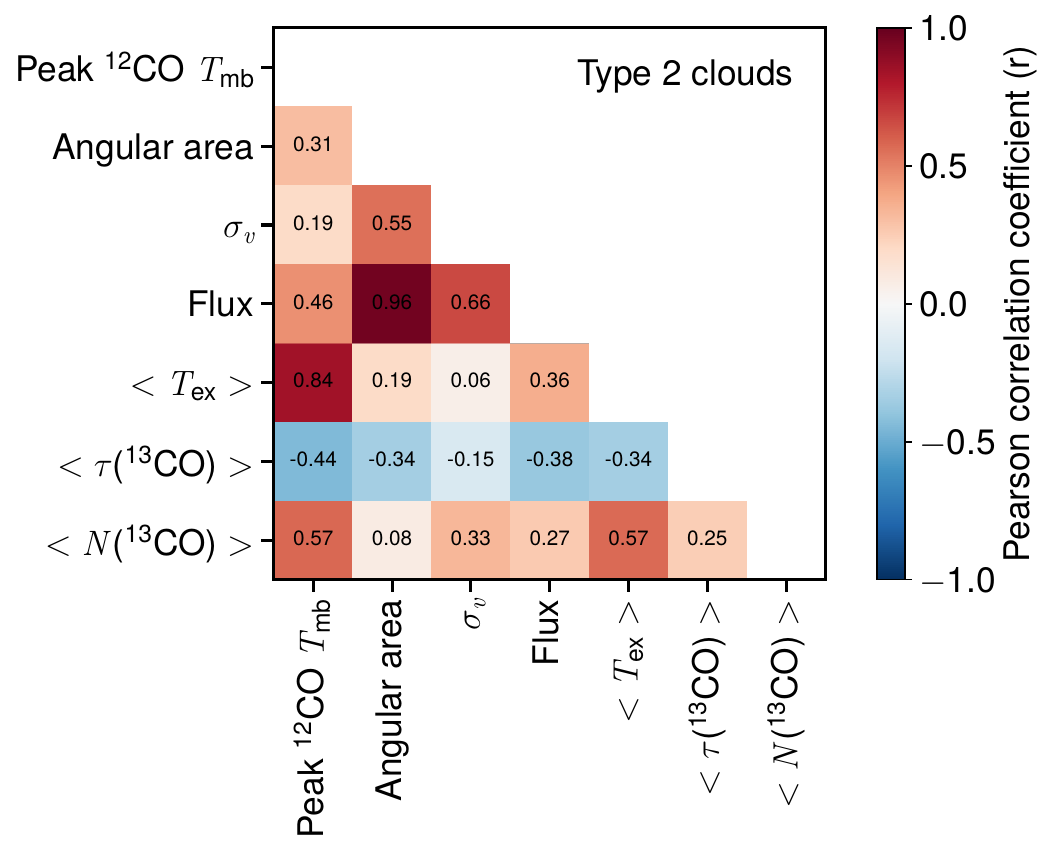}{0.45\textwidth}{}  \fig{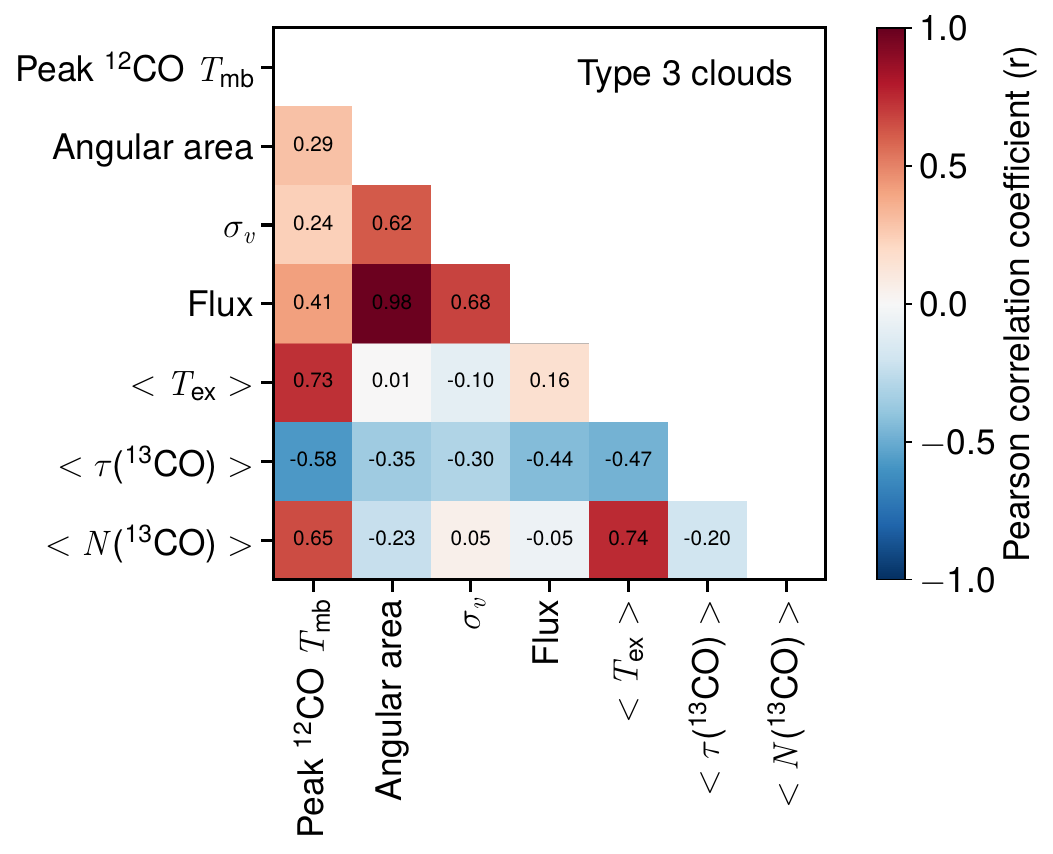}{0.45\textwidth}{}  }

\caption{Pearson correlation coefficients between measured properties and derived parameters for Type 2 (left) and Type 3 (right) clouds. The coefficients are calculated in logarithmic space. $\tau (^{13}\rm CO)$  exhibits weak correlations with the other quantities in both cloud types.  \label{fig:pearson} }
\end{figure*}

To provide an overview of the correlations between the measured properties, we compute the Pearson correlation coefficients for Type 2 and Type~3 clouds. As shown in Figure \ref{fig:pearson}, flux and angular area are strongly correlated. In contrast, the optical depth shows no clear correlation with other measured properties, apart from a weak correlation with column density. This lack of correlation reflects the fact that the \coss\ optical depth varies only modestly from Type 2 to Type 3 clouds.

The weak correlations between the mean column density and cloud scales, such as angular area and flux, suggest a weak dependence of the mean column density on cloud size. This result is broadly consistent with the surface density relation reported by \citet{1981MNRAS.194..809L}. In contrast, the peak column density shows a stronger correlation with cloud scales. Interestingly, the mean column density shows a tighter relationship with the excitation temperature. Since the mean column density is only weakly dependent on cloud size, clouds with higher peak column densities are expected to have more centrally concentrated gas distributions,  corresponding to steeper radial column density profiles. Detailed investigations of the Larson relations using accurate distance measurements will be presented in a separate work.

\begin{figure*}
\centering
  \includegraphics[scale=0.45]{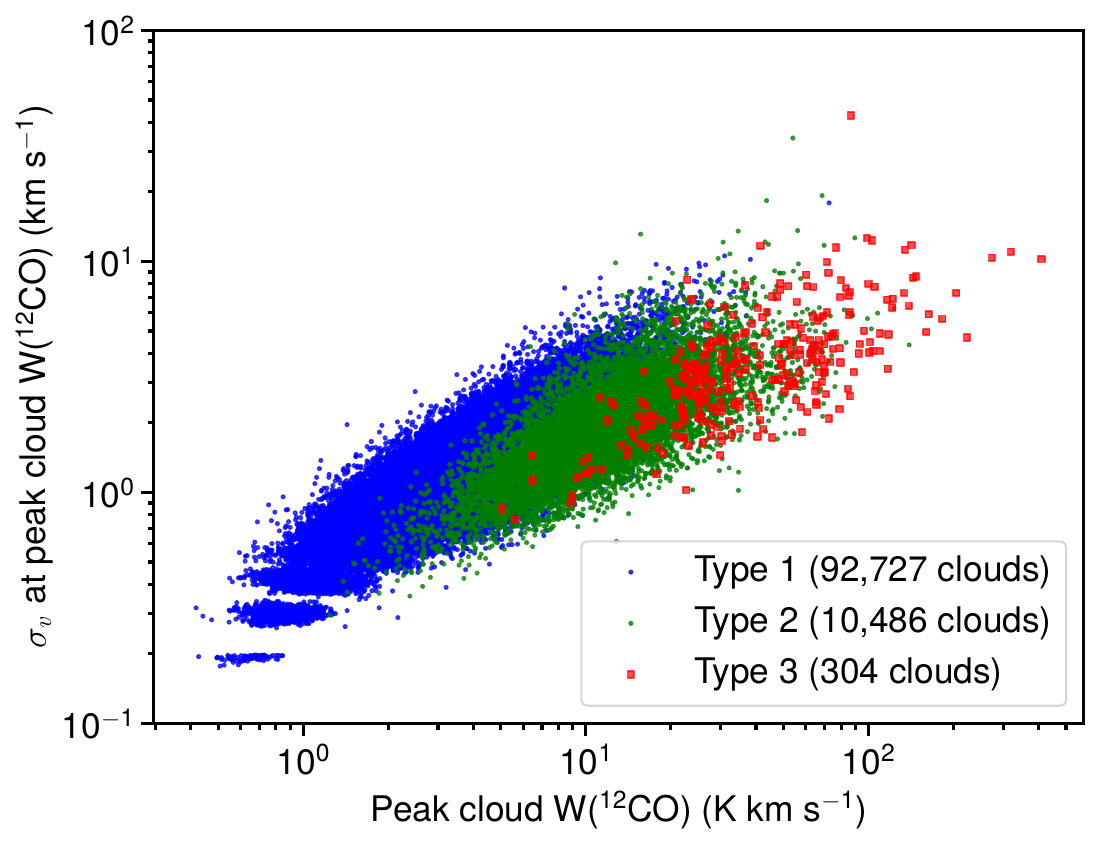}
    \caption{Scaling relation between the peak integrated intensity and the velocity dispersion measured at corresponding pixel positions. The three cloud types span distinct parameter ranges but follow a similar  increasing trend.  \label{fig:velAndPeak}}  
\end{figure*}

Beyond the Pearson correlation coefficients, we examine the relationship between the peak integrated intensity of \cofs\ and the corresponding velocity dispersion ($\sigma_{\mathit  v}$). As shown in Figure \ref{fig:velAndPeak}, these two quantities are positively correlated and exhibit a systematic shift from Type 1 to Type 3 clouds. This trend suggests that regions with higher excitation temperatures are associated with larger velocity dispersion.

\subsection{Two Methods of Estimating $N$($^{13}$CO) }

The column density of \coss\ can also be estimated under the optically thin assumption. The corresponding expression \citep[e.g.,][]{2023AJ....166..121W} is 
\begin{equation}\label{equ:N13v2}
N(^{13}\rm CO) =  2.42\times10^{14} \frac{\tau (^{13}\rm CO)}{1-e^{-\tau (^{13}\rm CO)}}  \frac{ 1+ 0.88/\mathit T_{\rm ex} }{1-e^{-5.29/\mathit T_{\rm ex}} } \mathrm \int \mathit T_\mathrm {mb}(^{13}\rm CO) \mathit d\mathit v \ cm^{-2},
\end{equation}
where $\int \mathit T_\mathrm {mb}(^{13}\rm CO) \mathit d\mathit v$ is the integrated intensity of the \coss\ spectrum and $\tau (^{13}\rm CO)$ is derived from Equation \ref{equ:tau13}.

\begin{figure*}
\centering
  \includegraphics[scale=0.5]{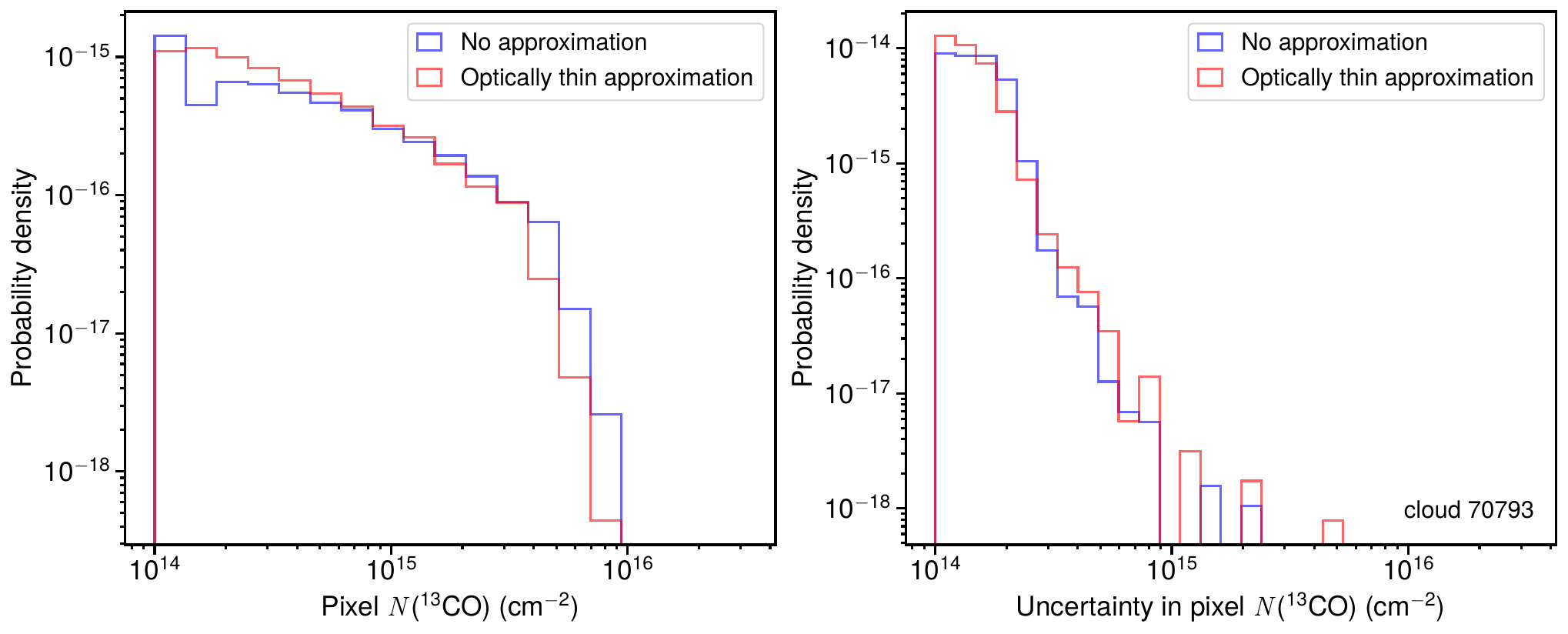}
    \caption{ Comparison of two methods for estimating \coss\ column density (left) and its uncertainty  (right).  The optically thin approximation (red) systematically underestimates the column density relative to the full radiative transfer solution (blue), while producing only a minor change in the associated uncertainties.  \label{fig:n13compare}}  
\end{figure*}

As shown in Figure~\ref{fig:n13compare}, for the representative Type 3 cloud (index 70793),  the column densities derived under the optically thin approximation are systematically lower than those obtained from Equation~\ref{equ:N13} by approximately 34\%. This difference exceeds the typical statistical uncertainty of $\sim$25\%, suggesting that the optically thin assumption may introduce a non-negligible bias in $N(^{13}\mathrm{CO})$ for individual clouds.

 \begin{figure*} 
 
\gridline{\fig{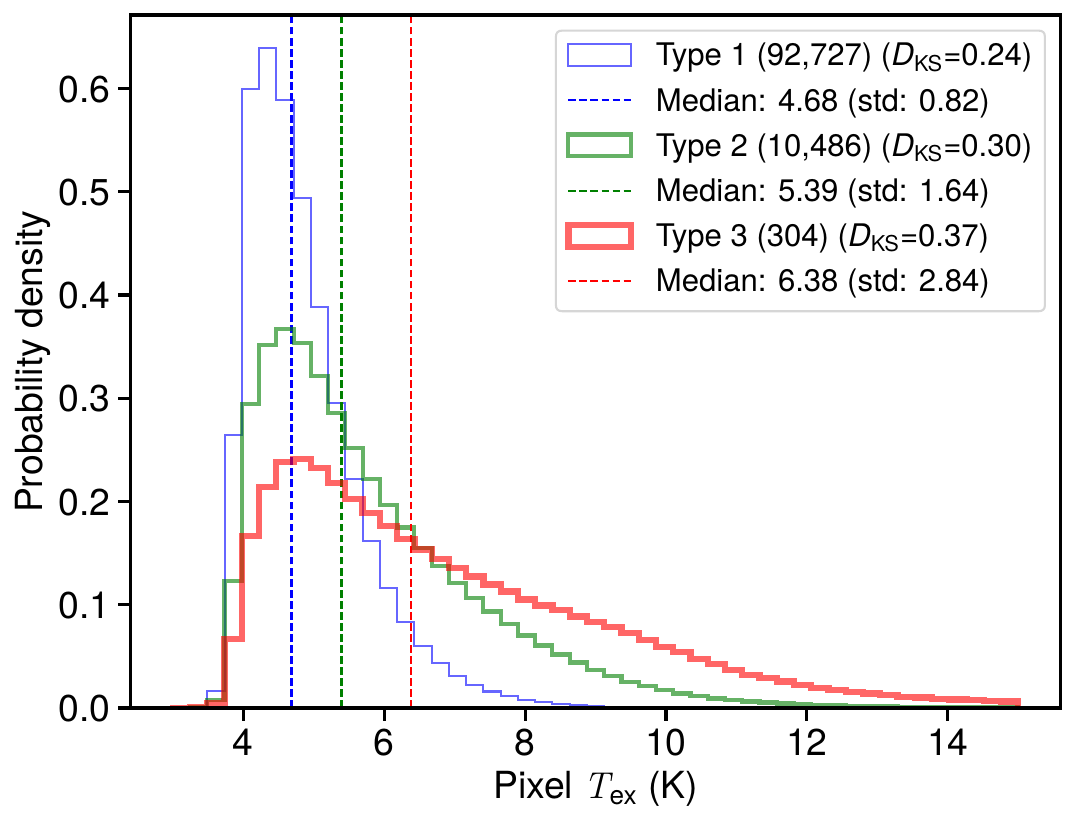}{0.33\textwidth}{}  \fig{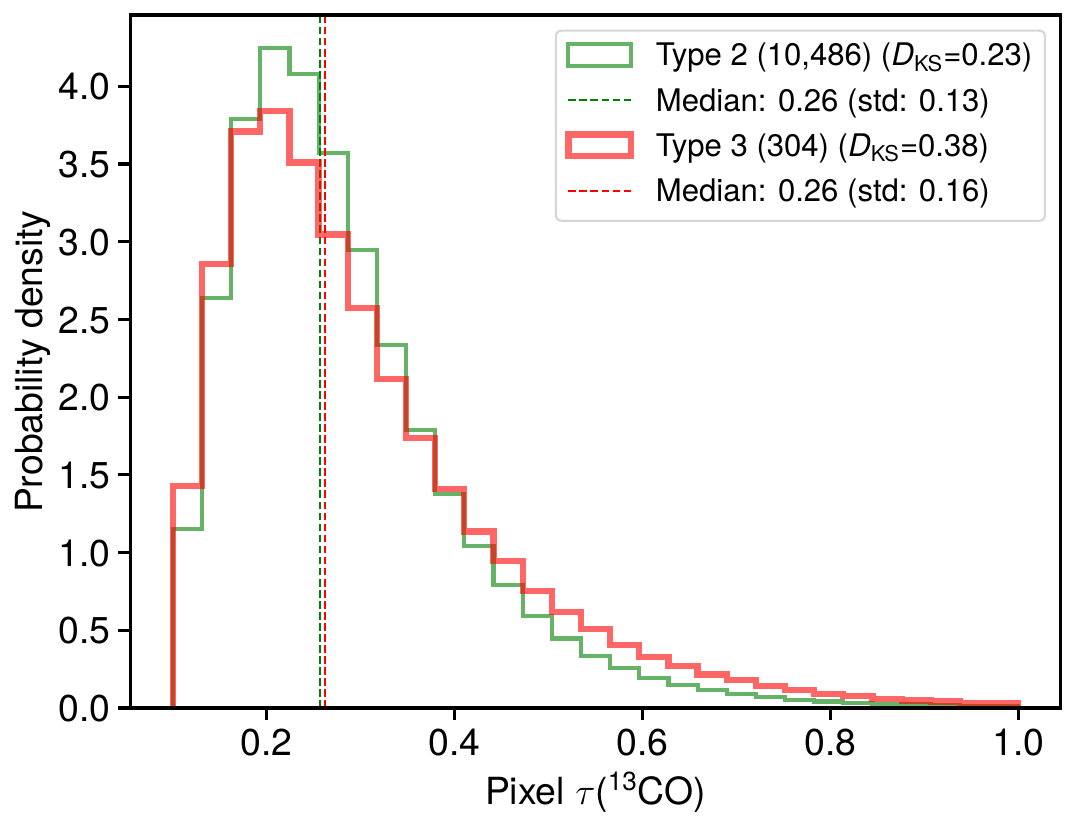}{0.33\textwidth}{}  \fig{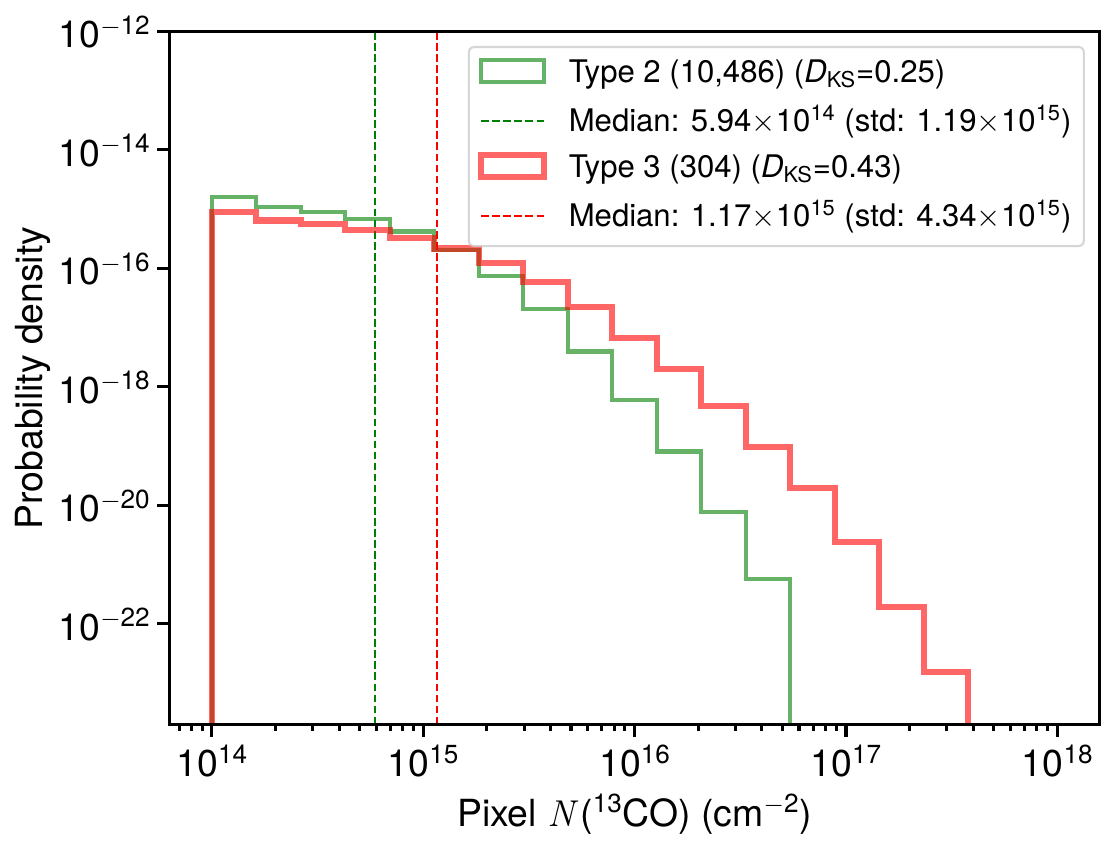}{0.33\textwidth}{} } 
\gridline{\fig{TexDistribution_cloudMean.pdf}{0.33\textwidth}{}  \fig{Tau13CODistribution_cloudMean.pdf}{0.33\textwidth}{}  \fig{N13CODistribution_cloudMean.pdf}{0.33\textwidth}{} } 
\caption{Distributions of pixel-wise \tex\ (left), $\tau(^{13}\rm CO)$ (middle), and $N(^{13}\rm CO)$ (right) for three cloud types ( top panels). Each distribution is constructed from all pixels in clouds of the corresponding type. This approach differs from the cloud-averaged distributions shown elsewhere, which are constructed from the mean values of individual clouds.  For comparison, the distributions of cloud mean values are reproduced in the bottom panels, and the K--S distances between the distributions of pixel-wise values and  cloud mean values are presented in the top panels.   \label{fig:pixelstat} }
\end{figure*}

\subsection{Statistics Based on Image Pixels}
\label{sec:pixelstat}

In our statistical analyses, we primarily use cloud-averaged properties, in which physical quantities are   averaged within individual clouds before statistical analysis. Alternatively, statistical analyses can also be performed directly on pixel values. To assess the robustness of the cloud-averaged results, we compare them with pixel-based distributions of $\mathit T_{\rm ex}$ (Type 1, Type 2, and Type 3 clouds), $\tau(^{13}\rm CO)$ (Type 2 and Type 3 clouds), and $N(^{13}\rm CO)$ (Type 2 and Type 3 clouds) in Figure \ref{fig:pixelstat}. The pixel-based distributions span broader dynamic ranges, while the systematic trend from Type~1 to Type~3 clouds remains evident. However, the peak positions are less well separated, likely due to the mixing of regions with different physical conditions in the pixel-based analysis.  Consequently, the two approaches yield distinct distributions, as indicated by the K-S distance; nevertheless, they produce broadly consistent statistical trends.

Beyond the choice of statistical methods, it is also important to consider the impact of analysis procedures on the derived results. For example, in the scaling relationship between the  \cofs\ and \coss\ flux per cloud, \citet{2023AJ....166..121W} reported a large dispersion at the low-flux end and attributed it to sensitivity limitations. In addition to uncertainties in $T_{\rm mb}$, baseline fluctuations may also contribute to flux uncertainties, although these effects were not explicitly quantified in that work. A comprehensive assessment of such algorithm-dependent uncertainties requires substantial effort, which is beyond the scope of this study. We defer a detailed investigation to future work.
 
\subsection{Hints for Formation and Evolution of Molecular Clouds }

The absence of a direct age indicator for molecular clouds has led to different scenarios for cloud formation and evolution, including bottom-up, top-down, and transient-cloud models \citep[e.g.,][]{2014prpl.conf....3D}. Although the evolutionary sequence of molecular clouds remains uncertain, the observed number fractions  of different cloud types provide basic constraints on possible scenarios.

In particular, Type 1 clouds, traced only by \cofs\ emission, are the most numerous and generally the smallest.  These small clouds show a relatively uniform spatial distribution, as demonstrated by \citet{2025ApJ...989...25Y}. Any cloud formation and evolution model should be able to account for the prevalence of this population.

The populations of denser clouds, such as Type 2 and Type 3 clouds, also provide useful constraints. Their relative fractions and clump and core  properties should be consistent with the proposed cloud evolution picture. For example, clouds detected in \cots\ account for only $\sim0.3\%$ of the total cloud population, indicating that clouds containing star formation activity \citep[e.g.,][]{1998ApJ...502..296O,2005A&A...440..151H} represent only a small fraction of the overall molecular cloud population.

Notably, for each cloud type, the median angular area for the emerging emission is $\sim$7 arcmin$^2$, including the median $^{12}$CO emitting area in Type 1 clouds, the median $^{13}$CO emitting area in Type 2 clouds, and the median C$^{18}$O emitting area in Type 3 clouds.  This feature may arise from the finite telescope beam size or limited spatial resolution. As a preliminary check, we compared the angular area distribution of Type 1 clouds in the FUGIN survey \citep{2017PASJ...69...78U} over the same Galactic region in the third quadrant. We identified 1788 FUGIN Type 1 clouds, based on the presence of FUGIN $^{12}$CO,  274 of which are associated with MWISP Type 1 clouds. The median angular area of those 274 FUGIN clouds is 1.3 arcmin$^2$, which is significantly lower than 7 arcmin$^2$. In this case, the angular size distribution  in a cloud sample may largely depend on the spatial resolution, as pointed out by \citet{2020SSRv..216...50C}. However, we expect that samples derived from the same datacube with the same algorithm may reflect the relative distributions among different cloud types \citep[e.g.,][]{2020MNRAS.497.4517S, 2022AJ....164...55Y}, such as cloud scaling relations.

\section{Conclusion}
\label{sec:conclusion}

We present a systematic census of the physical properties of 103,517 molecular clouds identified in the MWISP DR1 survey. Cloud properties and uncertainties are derived under the LTE assumption, and the analysis of cloud-averaged quantities reveals systematic trends among different cloud populations. This uniform dataset provides a statistical foundation for studies of molecular cloud formation and evolution,  clump and core  development, and star formation.

 
Our main results are summarized as follows:
\begin{enumerate}

   \item  Based on CO isotopologue detections, molecular clouds are classified into three types: Type 1, Type 2, and Type 3. Type 1 clouds are detected only in \cofs\ emission and are characterized by small angular sizes and low brightness. Type 2 clouds show both \cofs\ and \coss\ emission, while Type~3 clouds are detected in all three CO isotopologues and generally have larger angular extents and higher brightness temperatures.   

    \item  From Type 1 to Type 3 clouds,  additional CO isotopologues trace progressively denser gas components, and cloud properties show systematic increases in angular area, average brightness, velocity dispersion, CO flux, and column density. In contrast, the \coss\ optical depth shows only a slight increase from Type~2 to Type~3 clouds. These statistics are based on cloud-averaged quantities, while the internal optical-depth structure of individual clouds can vary substantially.

     \item Observational parameters of molecular clouds provide constraints on the regimes of cloud formation and evolution. In particular, the population fractions of the three cloud types (Type 1:Type 2:Type 3 $\approx$ 90:10:0.3), as well as the relationships among their physical properties, should be reproducible once observational conditions are properly taken into account. The weak correlation between mean column density and cloud scale (e.g., angular area and flux) suggests that the mean column density is relatively insensitive to cloud size.   Consequently, clouds with higher peak column densities are expected to have more centrally concentrated structures, corresponding to steeper internal density gradients.

    \item Toward higher-density regions,  \cofs\ and \cots gas exhibits a systematic structural transition. Comparisons of the equivalent line width, centroid offset, and line-profile similarity in Type 3 clouds indicate that molecular gas clumps and cores become  increasingly distinct from the surrounding lower-density material in both spatial and kinematic properties. Specifically, line-profile similarity decreases and centroid offsets increase toward larger, more evolved clouds.

   \item Observational uncertainties contribute significantly to uncertainties in the derived cloud parameters. The median relative uncertainties in $T_{\mathrm{ex}}$, $\tau(^{13}\mathrm{CO})$, $N(^{13}\mathrm{CO})$, $\tau(\mathrm{C}^{18}\mathrm{O})$, and $N(\mathrm{C}^{18}\mathrm{O})$ are   11\%, 38\%, 25\%, 33\%, and 25\%, respectively. The uncertainties estimated through standard error propagation should be regarded as lower limits because  they do not account for systematic effects arising from radiative-transfer assumptions, abundance variations, or beam filling factors. For cloud mass estimates, uncertainties in distance, column density, and CO abundance lead to a lower-limit uncertainty of $\sim$26\%. Such uncertainties directly propagate into derived quantities such as virial parameters and can blur the distinction between gravitationally bound and unbound  clouds.

    \item  Improved observational sensitivity would significantly improve the accuracy of derived parameters. A factor of $\sim$2.5 improvement in sensitivity would reduce uncertainties in excitation temperature and column density by approximately 50\%, and uncertainties in the optical depth could be reduced by about 70\%. In contrast, cloud mass estimates are less sensitive to spectral noise and are primarily limited by uncertainties in distance and CO abundance.
    \end{enumerate}

\begin{acknowledgments}


This research made use of the data from the Milky Way Imaging Scroll Painting (MWISP) project, which is a multi-line survey in  \cofs/\coss/\cots\ along the northern Galactic plane with the PMO-13.7m telescope. We are grateful to all the members of the MWISP working group, particularly the staff members at the PMO-13.7m telescope, for their long-term support.  This work was supported by the National SKA Program of China (2025SKA0140100). MWISP was sponsored by National Key R\&D Program of China with grants 2023YFA1608000 \& 2017YFA0402701 and by CAS Key Research Program of Frontier Sciences with grant QYZDJ-SSW-SLH047. C. Wang is grateful for the funding of National Natural Science Foundation of China through grant 12563004.

\end{acknowledgments} 
%

\section{Software tools}

\vspace{5mm}
\facilities{PMO-13.7m telescope}


\software{Astropy \citep{2013A&A...558A..33A}, SciPy \citep{2020SciPy-NMeth}.
          }



\appendix
\setcounter{table}{0}
\section{Formulas of Uncertainties}
\label{sec:formulaerror}
In this appendix, we list the formulas used to derive uncertainties in the excitation temperature, optical depths, and column density. These uncertainties account for the components propagated directly from the brightness temperature.

\subsection{$T_{\rm ex}$ }

 Denoting $T_{\rm max}(^{12}\rm CO)$ as $T_{\rm 12max}$ for clarity,  the uncertainty in  $T_{\rm ex}$ \citep{2008ApJ...679..481P}  can be written as 
\begin{equation}\label{equ:texError}
\sigma^2\left(T_{\rm ex}\right)= \left( \frac{\partial T_{\rm ex}}{\partial T_{\rm 12max}} \right)^2 \sigma^2\left( T_{\rm 12max} \right),
\end{equation}
 where $\sigma^2$ means variance. The partial derivative is given by  
 \begin{equation}\label{equ:partialTexTmb}
  \frac{\partial T_{\rm ex}}{\partial  T_{\rm 12max}}  = \frac{T^2_{\rm ex} e^{-5.5/T_{\rm ex}} }{  \left( T_{\rm 12max} +0.82 \right)^2 }.
\end{equation}

\subsection{$\tau(^{13}\rm CO)$}
 
To avoid excessive  parentheses, we denote $T_{\rm max}(^{13}\rm CO)$ and $\tau(^{13}\rm CO)$ as $T_{\rm 13max}$ and  $\tau_{13}$.  Because $T_{\rm 13max}$ and $T_{\rm ex}$ are independent in Equation \ref{equ:tau13}, the uncertainty in $\tau_{13}$   can be expressed as 
\begin{equation}\label{equ:tau13Error}
\sigma^2(\tau_{13}) = \left(\frac{\partial \tau_{13}}{\partial T_{\rm 13max}}\right)^2\sigma^2(T_{\rm 13max}) +\left(\frac{\partial \tau_{13}}{\partial T_{\rm ex}}\right)^2\sigma^2(T_{\rm ex}),
\end{equation}
where $\sigma^2(T_{\rm ex})$ is obtained from Equation \ref{equ:texError}. The partial derivatives  with respect to $T_{\rm 13max}$ and $T_{\rm ex}$ are given by  
 \begin{equation}\label{equ:partialT13max}
  \frac{\partial \tau_{13}}{\partial T_{\rm 13max}} = \frac{e^{\tau_{13}} -1}{  T_{\rm 13max} }
\end{equation} 
and 
 \begin{equation}\label{equ:partialtauTex13}
  \frac{\partial \tau_{13}}{\partial T_{\rm ex} } =  - \frac{27.98 e^{\tau_{13}}\left( 1-e^{-\tau_{13} } \right)^2 e^{5.29/\mathit T_{\rm ex} } } {T_{\rm 13max}T^2_{\rm ex}\left(e^{5.29/\mathit T_{\rm ex} }  -1\right)^2 },
\end{equation}
respectively.

\subsection{$N(^{13}\rm CO)$}


The product rule is used to derive the uncertainty of $N(^{13}\rm CO)$. For the same reason mentioned above, we denote  $N(^{13}\rm CO)$ and $\tau_\mathit v(^{13}\rm CO)$ as $N_{13}$ and $\tau_{13v}$, respectively.  The uncertainty in $N_{13}$ is given by 
\begin{equation}\label{equ:N13Error}
\sigma^2(N_{13}) =  \left(\frac{\partial N_{13}}{\partial T_{\rm ex}}\right)^2\sigma^2(T_{\rm ex})+ \sum \left(\frac{\partial N_{13}}{\partial T_{\rm 13v}}\right)^2\sigma^2(T_{\rm 13v}),
\end{equation}
where $T_{\rm 13v}$ is the brightness temperature in each velocity channel  of a \coss\ spectrum. Under the one-dimensional uncertainty approximation, $\sigma^2(T_{\rm 13v})$ is identical for all velocity channels.

The partial derivative of $N_{13}$ with respect to  $T_{\rm 13v}$ is 
\begin{equation}\label{equ:N13partialT13v}
\frac{\partial N_{13}}{\partial T_{\rm 13v}}= \frac{ N_{13} }{  \int \tau_{13v} \mathit d\mathit v  } \frac{\partial \tau_{13v}}{\partial T_{\rm 13v}}\Delta v,
\end{equation}
where $ \frac{\partial \tau_{13v}}{\partial T_{\rm 13v}}$ can be obtained from Equation \ref{equ:partialT13max} for each velocity channel and $\Delta v$ is the velocity interval between adjacent channels. 

The partial derivative of $N_{13}$ with respect to $T_{\rm ex}$ is 
\begin{equation}\label{equ:N13partialTex}
  \frac{\partial N_{13}}{\partial T_{\rm ex}}=  N_{13}   \left(\frac{1}{T_{\rm ex} +0.88} + \frac{  5.29e^{-5.29/T_{\rm ex}}  }{ T^2_{\rm ex}(1-e^{-5.29/\mathit T_{\rm ex}}  ) } +    \frac{ \mathrm \int \frac{\partial \tau_{13v}}{\partial T_{\rm ex}} \mathit d\mathit v}{  \int \tau_{13v} \mathit d\mathit v  } \right),
\end{equation}
where $ \frac{\partial \tau_{13v}}{\partial T_{\rm ex}}$ can be derived from Equation \ref{equ:partialtauTex13} but for each velocity channel.

\subsection{$\tau(\rm C^{18}O)$}

The uncertainty formulas for the optical depth and column density of \cots\ are analogous to those of \coss, differing only by minor modifications to the relevant parameters. Denoting $T_{\rm max}({\rm C}^{18}{\rm O})$ and $\tau({\rm C}^{18}{\rm O})$ as $T_{\rm 18max}$ and $\tau_{18}$, respectively, the uncertainty in $\tau_{18}$ can be expressed as
\begin{equation}\label{equ:tau18Error}
\sigma^2(\tau_{18}) = \left(\frac{\partial \tau_{18}}{\partial T_{\rm 18max}}\right)^2\sigma^2(T_{\rm 18max}) +\left(\frac{\partial \tau_{18}}{\partial T_{\rm ex}}\right)^2\sigma^2(T_{\rm ex}), 
\end{equation}
where $\sigma^2(T_{\rm ex})$ is obtained from  Equation \ref{equ:texError}. The partial derivatives  with respect to $T_{\rm 18max}$ and $T_{\rm ex}$ are given by  
 \begin{equation}\label{equ:partialT18max}
  \frac{\partial \tau_{18}}{\partial T_{\rm 18max}} = \frac{e^{\tau_{18}} -1}{  T_{\rm 18max} }
\end{equation}
and 
 \begin{equation}\label{equ:partialtauTex18}
  \frac{\partial \tau_{18}}{\partial T_{\rm ex} } =  - \frac{27.77 e^{\tau_{18}}\left( 1-e^{-\tau_{18} } \right)^2 e^{5.27/\mathit T_{\rm ex} } } {T_{\rm 18max}T^2_{\rm ex}\left(e^{5.27/\mathit T_{\rm ex} }  -1\right)^2 },
\end{equation}
respectively.

\subsection{$N(\rm C^{18}O)$}

For brevity, we denote $N(\rm C^{18}O)$ and $\tau(\rm C^{18}O)$  as $N_{18}$ and $\tau_{18}$, respectively. The uncertainty in $N_{18}$ is given by 
 
\begin{equation}\label{equ:N18Error}
\sigma^2(N_{18}) =  \left(\frac{\partial N_{18}}{\partial T_{\rm ex}}\right)^2\sigma^2(T_{\rm ex})+ \sum \left(\frac{\partial N_{18}}{\partial T_{\rm 18v}}\right)^2\sigma^2(T_{\rm 18v}),
\end{equation}
where $T_{\rm 18v}$ is the brightness temperature in each velocity channel  of a \cots\ spectrum. Under the one-dimensional uncertainty approximation, $\sigma^2(T_{\rm 18v})$ is identical for all velocity channels.

The partial derivative of $N_{18}$ with respect to  $T_{\rm 18v}$ is 
\begin{equation}\label{equ:N18partialT18v}
\frac{\partial N_{18}}{\partial T_{\rm 18v}}= \frac{N_{18}}{ \int \tau_{18v} \mathit d\mathit v } \frac{\partial \tau_{18v}}{\partial T_{\rm 18v}}\Delta v,
\end{equation}
where $ \frac{\partial \tau_{18v}}{\partial T_{\rm 18v}}$ can be obtained from Equation \ref{equ:partialT18max} for each velocity channel and $\Delta v$ is the velocity interval between adjacent channels.

 The partial derivative of $N_{18}$ with respect to $T_{\rm ex}$ is 
\begin{equation}\label{equ:N18partialTex}
  \frac{\partial N_{18}}{\partial T_{\rm ex}}=  N_{18}   \left(\frac{1}{T_{\rm ex} +0.88} + \frac{  5.27e^{-5.27/T_{\rm ex}}  }{ T^2_{\rm ex}(1-e^{-5.27/\mathit T_{\rm ex}}  ) } +    \frac{ \mathrm \int \frac{\partial \tau_{18v}}{\partial T_{\rm ex}} \mathit d\mathit v}{  \int \tau_{18v} \mathit d\mathit v  } \right),
\end{equation}
where $ \frac{\partial \tau_{18v}}{\partial T_{\rm ex}}$ can be derived from Equation \ref{equ:partialtauTex18} but for each velocity channel.

\section{Definition of Centroid}
\label{sec:centroid}

The centroid of an integrated intensity map is defined as the weighted average of $l$ and $b$. Denoting the coordinates of cloud pixels as ($l_i$, $b_i$), the formula for the $l$-coordinate of the centroid  is 

\begin{equation}\label{equ:lcentroid}
  l=\frac{\sum_i l_i I_i}{\sum_i I_i},
\end{equation}
where $I_i$ is the corresponding integrated intensity.

Similarly, the formula for the $b$-coordinate of the centroid  is 
\begin{equation}\label{equ:bcentroid}
  b=\frac{\sum_i b_i I_i}{\sum_i I_i}.
\end{equation}

Because the  MWISP survey region lies close to the Galactic plane, the distance between two cloud centroids is 
\begin{equation}\label{equ:discen}
  \Delta = \sqrt{(l_1-l_2)^2+(b_1-b_2)^2},
\end{equation}
where $l_1$, $l_2$, $b_1$, $b_2$ are the Galactic coordinates of the two centroids.

\section{Similarity Index of Line Profile}
\label{sec:similarity}

To quantify the similarity between two spectral line profiles (e.g., two CO isotopologues), we propose a Channel-wise Windowed Spectral Similarity (CWSS) metric that captures local structural features.

The first step of CWSS is vectorization. Let $T(v_i)$ denote the brightness temperature  at velocity channel $v_i$. For each  $v_i$, we define a two-component vector $\left(L_i, R_i\right)$  that characterizes the local spectral structure by integrating intensities within a velocity radius of 1 \kms\ (approximately 5 channels). The 1 \kms\ radius (i.e., a 2 \kms\ window) sets the scale over which the similarity is evaluated; modest variations in the window size do not significantly affect the results. The two components are defined as  
\begin{equation}\label{equ:vector}
L_i=\int_{v_i-1}^{v_i}  T(v)  dv, \ R_i=\int_{v_i }^{v_i+1}  T(v)  dv, 
\end{equation}
where $\left(L_i, R_i\right)$ forms a local feature vector describing the backward and forward integrated emission around $v_i$.

The second step is normalization. Since we are primarily interested in the shape of the profiles, we normalize $\left(L_i, R_i\right)$ by dividing both components by the larger value: 
\begin{equation}\label{equ:norm}
L_i^{\rm norm}=  \frac{L_i}{\mathrm{max}\left(L_i, R_i\right)}, \ R_i^{\rm norm}= \frac{R_i}{\mathrm{max}\left(L_i, R_i\right)}. 
\end{equation}

The third step is to compute the channel-wise dissimilarity between two profiles: 
\begin{equation}\label{equ:si}
s_i=\mathrm{max}\left(\left|L_i^{\rm norm(1)}-L_i^{\rm norm(2)}\right|, \left|R_i^{\rm norm(1)}-R_i^{\rm norm(2)}\right|\right),
\end{equation}
where $\left(L_i^{\rm norm(1)}, R_i^{\rm norm(1)}\right)$ and $\left(L_i^{\rm norm(2)}, R_i^{\rm norm(2)}\right)$ are the normalized vectors for the two profiles. We refer to $s_i$ as a dissimilarity measure, as larger values indicate greater differences.

The final step is to compute an overall dissimilarity across a target velocity range using the root-mean-square of $s_i$:
\begin{equation}\label{equ:s}
S=\sqrt{\frac{1}{N} \sum_{i=1}^N s_i^2 },
\end{equation}
where $N$ is the total number of velocity channels. We find that channel-wise dissimilarity alone is insufficient to fully describe the similarity between two line profiles. We therefore introduce a matching fraction $f$, defined as the fraction of channels with $s_i<0.25$. The threshold 0.25 is approximately 1 $\sigma$ below the mean value of $s$ for  samples derived from random vectors. Specifically,  
\begin{equation}\label{equ:f}
f=\frac{1}{N}  \sum_{i=1}^N \mathbf 1\left(s_i < 0.25\right),
\end{equation}
where $\mathbf1\left(\cdot \right)$ is the indicator function.

The final similarity metric is defined as
\begin{equation}\label{equ:sim}
\mathrm{CWSS}=\frac{f}{S}.
\end{equation}
This formulation ensures that the metric reflects both local structural differences (through $S$) and the overall agreement between profiles (through $f$).

\end{document}